\documentclass[journal,10pt]{IEEEtran}
\makeatletter
\def\endthebibliography{% 
    \def\@noitemerr{\@latex@warning{Empty `thebibliography' environment}}%
    \endlist
}
\makeatother

\usepackage{cite}

\usepackage[pdftex]{graphicx}
\usepackage[caption=false,font=footnotesize]{subfig}
\usepackage{tikz}
\usetikzlibrary{arrows.meta, positioning, shapes.geometric}
\usepackage{amsmath}
\usepackage{mathtools, cuted}
\usepackage{amssymb}
\usepackage{bm}
\usepackage{mathrsfs}
\usepackage{breqn}
\usepackage{bbm}
\usepackage{booktabs}

\usepackage{pifont}
\usepackage{xcolor}
\usepackage{url}
\usepackage{lettrine}
\usepackage{lipsum}
\usepackage{siunitx}
\usepackage{soul}
\usepackage{array}
\usepackage[inline]{enumitem}
\usepackage{epsfig}
\usepackage{filecontents}

\usepackage{algpseudocode}
\usepackage{algorithm, tabularx}
\usepackage{multirow}
\newcolumntype{L}[1]{>{\raggedright\let\newline\\\arraybackslash\hspace{0pt}}m{#1}}
\newcolumntype{C}[1]{>{\centering\let\newline\\\arraybackslash\hspace{0pt}}m{#1}}
\newcolumntype{R}[1]{>{\raggedleft\let\newline\\\arraybackslash\hspace{0pt}}m{#1}}
\newlength{\maxwidth}

\makeatletter
\newcommand{\multiline}[1]{%
	\begin{tabularx}{\dimexpr\linewidth-\ALG@thistlm}[t]{@{}X@{}}
		#1
	\end{tabularx}
}
\makeatother
\algdef{SE}[SUBALG]{Indent}{EndIndent}{}{{\algorithmicend\ }}
\algtext*{Indent}
\algtext*{EndIndent}

\usepackage{amsthm}
\newtheorem{theorem}{Theorem}

\newtheorem{lemma}[theorem]{Lemma}
\newtheorem{corollary}{Corollary}[theorem]
\theoremstyle{remark}

\begin{document}

\title{Multiple-ARIS-Aided Multi-Group Multicasting: From Signal Nulling to Preserving}

\author{Hong-Bae Jeon,~\IEEEmembership{Member,~IEEE} and Hyeongtaek Lee,~\IEEEmembership{Member,~IEEE}%
\thanks{\textit{(Corresponding Author: Hyeongtaek Lee)}}%
\thanks{H.-B. Jeon is with the School of Electronic Engineering, Soongsil University, Seoul, Korea (e-mail: hongbae08@ssu.ac.kr).}%
\thanks{H. Lee with the Department of Electronic and Electrical Engineering, Ewha Womans University, Seoul, Korea (e-mail: htlee@ewha.ac.kr).}
}

\maketitle
\begin{abstract}
%This paper investigates distributed multiple-ARIS-assisted multi-group multicasting systems, where each ARIS is positioned to provide localized channel enhancement for a user group. To address the inter-group interference in multi-group multicasting systems, we consider a joint design of BS beamforming and ARIS reflection under amplified-noise and power constraints, and propose two complementary approaches; The BD-A framework suppresses inter-group interference through null-space projection combined with SDR-based ARIS optimization, while the MTZF-A framework leverages representative channels to enable a low-complexity design that balances useful signal strength, interference, and ARIS-induced noise. In particular, the MTZF-A formulation leads to an efficient update rule with favorable computational scaling. Simulation results confirm that the proposed approaches outperform conventional benchmarks and closely approach a near-optimal brute-force reference. Furthermore, their relative performance varies with the operating conditions, where MTZF-A is preferable in signal-limited regimes, while BD-A is more effective when interference becomes dominant. These results demonstrate that distributed ARIS architectures offer a flexible and scalable solution for next-generation multicasting systems.
This paper investigates distributed multiple active-RIS (ARIS)-assisted multi-group multicasting systems, where each ARIS provides localized channel enhancement for a user group. To mitigate inter-group interference, we jointly design the base-station (BS) beamforming and ARIS reflection under amplified-noise and power constraints, and propose two complementary frameworks. The block-diagonalization framework for ARIS (BD-A) framework eliminates inter-group interference via null-space projection with semidefinite relaxation (SDR)-based ARIS optimization, while the multicasting-tailored zero-forcing framework for ARIS (MTZF-A) framework exploits representative channels to achieve a low-complexity design that balances signal preservation, interference suppression, and ARIS-induced noise. The resulting MTZF-A admits an efficient update rule with favorable computational scaling. Simulation results demonstrate that the proposed frameworks outperform baselines and approach a near-optimal brute-force reference. Moreover, MTZF-A is preferable in signal-limited regimes, whereas BD-A becomes advantageous in interference-limited regimes, highlighting the flexibility of distributed ARIS architectures for sixth-generation (6G) multicasting systems.
\end{abstract}

\begin{IEEEkeywords}
Active reconfigurable intelligent surface (ARIS), multi-group multicasting, alternative optimization.
\end{IEEEkeywords}

\IEEEpeerreviewmaketitle
\section{Introduction}
\label{sec:intro}
\lettrine{T}{he} rapid growth of wireless data traffic has made content delivery to multiple users an increasingly important functionality in sixth-generation (6G) communications systems~\cite{ss6g, mapxmag, yhFD}. In many practical services, such as live video streaming, software distribution, public information dissemination, and group-oriented immersive applications, multiple users request identical data, making physical-layer multicasting an efficient transmission paradigm~\cite{multicastmag, multicastntn, hjcoop}. In particular, multi-group multicasting enables a base station (BS) to simultaneously serve multiple user groups, where each group requests a common message while different groups receive different streams~\cite{mmmosea, mmmum}. By exploiting spatial multiplexing in the downlink, multi-group multicasting can significantly improve spectral efficiency and resource utilization compared with orthogonal transmission. However, these advantages come with a fundamental challenge: although there is no intra-group interference because users in the same group decode the same data stream, severe inter-group interference arises when multiple multicast streams are transmitted over the same time-frequency resource~\cite{mmmf}.

This interference structure makes the beamforming design for multi-group multicasting fundamentally different from that of conventional unicast transmission. In addition to suppressing inter-group interference, the transmitter must also account for the multicast bottleneck within each group, since the achievable group rate is determined by the worst-user in that group~\cite{mmmf, mmmosea, mmmum}. As a result, the beamforming problem is inherently coupled across users and groups, and a favorable tradeoff between interference suppression, useful signal preservation, and computational complexity becomes essential. Classical studies on multi-group multicasting and linear beamforming techniques were extended in~\cite{lmmvt} from unicast systems to jointly serve multiple groups sharing the same resource, where zero-forcing (ZF), minimum-mean-square-error (MMSE), and signal-to-interference-noise ratio (SINR)-balancing approaches were adapted to suppress inter-group interference while maintaining computational efficiency. Subsequently, the problem was rigorously formulated in~\cite{mmmosea} as non-convex max-min fairness (MMF) problems, and semidefinite relaxation (SDR)-based approaches were adopted, albeit with high computational complexity. 

To overcome this limitation, successive convex approximation (SCA) and low-complexity precoding strategies were developed in~\cite{mmmum}, particularly for massive multiple-input-multiple-output (MIMO) systems, enabling scalable designs while still addressing inter-group interference and SINR constraints. In parallel,~\cite{mmmf} also investigated the same system by explicitly incorporating practical aspects such as pilot-based CSI acquisition, pilot contamination, and co-pilot assignment, thereby revealing fundamental trade-offs between pilot overhead, interference management, and achievable spectral efficiency by solving MMF problem. Building upon these advances, low-complexity multicasting algorithms exploiting this structure, as well as emerging techniques such as rate-splitting~\cite{ratemm}, have been proposed to further enhance performance and scalability, especially in large-scale systems.

Despite these advances, the performance of conventional multicasting frameworks remains fundamentally limited by the fixed wireless propagation environment. To overcome this limiation, reconfigurable intelligent surface (RIS) has emerged as a promising technology for shaping the wireless propagation environment in a programmable manner~\cite{RIST, RISvtm}. By appropriately controlling the reflection coefficients of a large number of low-cost elements, RIS can improve channel conditions, extend coverage, and enhance communication reliability. Motivated by these benefits, RIS-assisted transmission has been extensively studied for various wireless scenarios, including beamforming design~\cite{Luo_TVT23_RIS_ISAC, btris}, channel estimation~\cite{CE1}, and deployment optimization~\cite{HBRIS}. In multicast systems, RIS is especially appealing since they can strengthen weak links and thus alleviate the worst-user bottleneck that limits each multicast group~\cite{mrismu, MMM}. Accordingly, prior works have investigated RIS-assisted single~\cite{mriscov} and multi-group~\cite{DRLaris} multicast systems under design objectives including energy-efficiency~\cite{mriseeo} and sum-rate~\cite{mriscomp, MMM}. These studies confirm that RIS can provide meaningful gains in multicast settings by improving the effective channels of disadvantaged users.

Nevertheless, most existing works have focused on passive-RIS (PRIS), whose reflected signal is purely phase-adjusted without active amplification: the cascaded BS-RIS-user link experiences multiplicative path loss, and the passive surface cannot compensate for this attenuation except through array gain~\cite{DF, HBRIS}. This limitation becomes particularly restrictive in multi-group multicasting systems with distributed user groups, where the propagation conditions can vary significantly across groups and the BS must balance multiple conflicting objectives at once~\cite{MMM, DRLaris}. In such regimes, simply increasing the number of reflecting elements may not be sufficient to provide strong and uniform group-wise enhancement, especially when some groups are far from the BS or require aggressive interference management.

These observations make active-RIS (ARIS) an appealing alternative~\cite{aristut, aris1}. By incorporating amplification circuits into the reflecting elements, ARIS can not only reshape the propagation channel but also partially compensate for the severe attenuation of the cascaded links, thereby offering stronger link enhancement than its passive counterpart~\cite{aris5, aris8, HBFASARIS, wuo, FARIS}. Prior works have demonstrated that ARIS can significantly enhance system performance across a variety of scenarios, including joint beamforming optimization with sub-connected architectures~\cite{aris2, arissub22}, signal-to-noise-ratio (SNR)-oriented analyses under identical power budgets compared to PRIS~\cite{aris4, aris5}, and its integration with emerging paradigms such as high-altitude-platform (HAP)~\cite{HBRIS22, arisjsachap} and integrated-sensing-and-communications (ISAC)~\cite{crbaris, arissub22}, as well as developing efficient linear-time configuration~\cite{Doh}.  %Furthermore, ARIS has been studied under average sum-rate maximization~\cite{aris8} and power minimization~\cite{aris7} frameworks with partial CSI, as well as through efficient linear-time configuration methods~\cite{Doh}. 
These findings collectively highlight the superior flexibility of ARIS over conventional PRIS in shaping the end-to-end link performance, particularly attractive for multi-group multicasting, where improving the weakest effective channels can directly translate into a higher group rate and improved fairness across groups. Moreover, when multiple ARISs are distributed near different user clusters, they enable group-specific channel enhancement~\cite{maris11, maris22}, naturally aligning with multi-group multicasting. In this architecture, the BS controls inter-group interference in the transmit domain, while each ARIS locally reinforces its intended group through propagation shaping.

However, the introduction of ARIS also brings new technical challenges that do not arise in conventional PRIS. Unlike PRIS, ARIS actively amplifies not only the desired incident signal but also thermal noise, and its operation must satisfy explicit output-power constraints determined by the active reflection circuitry~\cite{aris4, aris5, aris1}. Therefore, the design objective can no longer be formulated solely in terms of desired-signal alignment or passive phase optimization. Instead, the BS beamforming and ARIS coefficients must be jointly optimized by carefully balancing four coupled factors: intended signal enhancement, inter-group interference suppression, ARIS-induced noise amplification, and per-surface power consumption. %This substantially changes both the problem structure and the algorithm design.
As a result, the extension from PRIS-based multi-group multicasting to ARIS-based framework is nontrivial and deserves further dedicated investigation. Accordingly, to the best of our knowledge, distributed multi-group multicasting with multiple ARISs has not been systematically studied yet. Existing studies on multiple-RIS-assisted multicasting mainly focus on PRIS, and thus do not reveal the distinct signal-noise-power tradeoff introduced by active reflection~\cite{MMM, DRLaris}; even studies considering ARIS have been limited to single-ARIS deployments~\cite{drlarismm, rsarismm}, leaving scalability to multiple-ARIS-assisted multicast network unexplored. Hence, there is a clear need for new design frameworks tailored to distributed multiple-ARIS-assisted multi-group multicasting systems.

Motivated by the above and~\cite{MMM}, this paper investigates a downlink multi-group multicasting system assisted by multiple distributed ARISs, where each ARIS is deployed near a user group to provide localized and group-specific channel enhancement. By leveraging the capability of ARIS, the proposed design effectively strengthens the cascaded links while mitigating the multicast bottleneck across groups. The main contributions of this work is given as follows:
\begin{itemize}
\item We propose a distributed multiple-ARIS-assisted multi-group multicasting framework, where each ARIS is deployed near a user group to provide localized propagation enhancement. Under this architecture, we formulate the joint design of the BS beamforming and ARIS reflection coefficients by explicitly accounting for inter-group interference, ARIS-induced amplified noise, and per-ARIS output-power constraints.%, thereby extending conventional PRIS-based multicasting formulations to the active-reflection regime.

\item We develop a block-diagonalization framework for ARIS (BD-A), where the BS beamforming eliminates the inter-group interference through null-space projection and each ARIS is optimized to maximize the worst-user SINR of its corresponding group. To handle the resulting non-convex ARIS design problem under amplified-noise and active-power constraints, we derive an SDR-based formulation with bisection search and incorporate it into an alternating-optimization procedure.

\item To overcome the high complexity of BD-A, we further develop a low-complexity multicasting-tailored ZF framework for ARIS (MTZF-A) by extending the MTZF principle for PRIS in~\cite{MMM} to the ARIS setting. By introducing representative channel (RC) for multicast groups, we reveal the RC-domain structure of the beamformer, explicitly characterize the induced intended-signal loss and ARIS-amplified noise, and formulate an ARIS-aware design criterion that jointly balances signal preservation, residual interference suppression, and active-noise control. For the proposed MTZF-A framework, we reformulate the ARIS design as a constrained generalized Rayleigh quotient problem and develop an efficient fractional-programming and successive-convex-approximation (FP-SCA)-based solution. In particular, we derive an element-wise update rule together with an bisection procedure for the associated dual variables, leading to a much more favorable complexity scaling than the SDR-based BD-A framework. %and making it suitable for practical large-scale multiple-ARIS deployments.

\item Through extensive numerical results, we demonstrate that the proposed frameworks significantly outperform conventional benchmarks in terms of sum-rate and fairness, while operating close to a near-optimal brute-force search (BFS) reference. The results further reveal a clear regime-dependent tradeoff: MTZF-A is preferable in signal-limited regimes where preserving the effective signal component is critical, whereas BD-A becomes more advantageous in interference-limited regimes with sufficiently large spatial degree-of-freedom (DoF).
\end{itemize}

\section{System Model and Problem Formulation}
\begin{figure}[t]
	\begin{center}
		\includegraphics[width=0.9\columnwidth,keepaspectratio]%
		{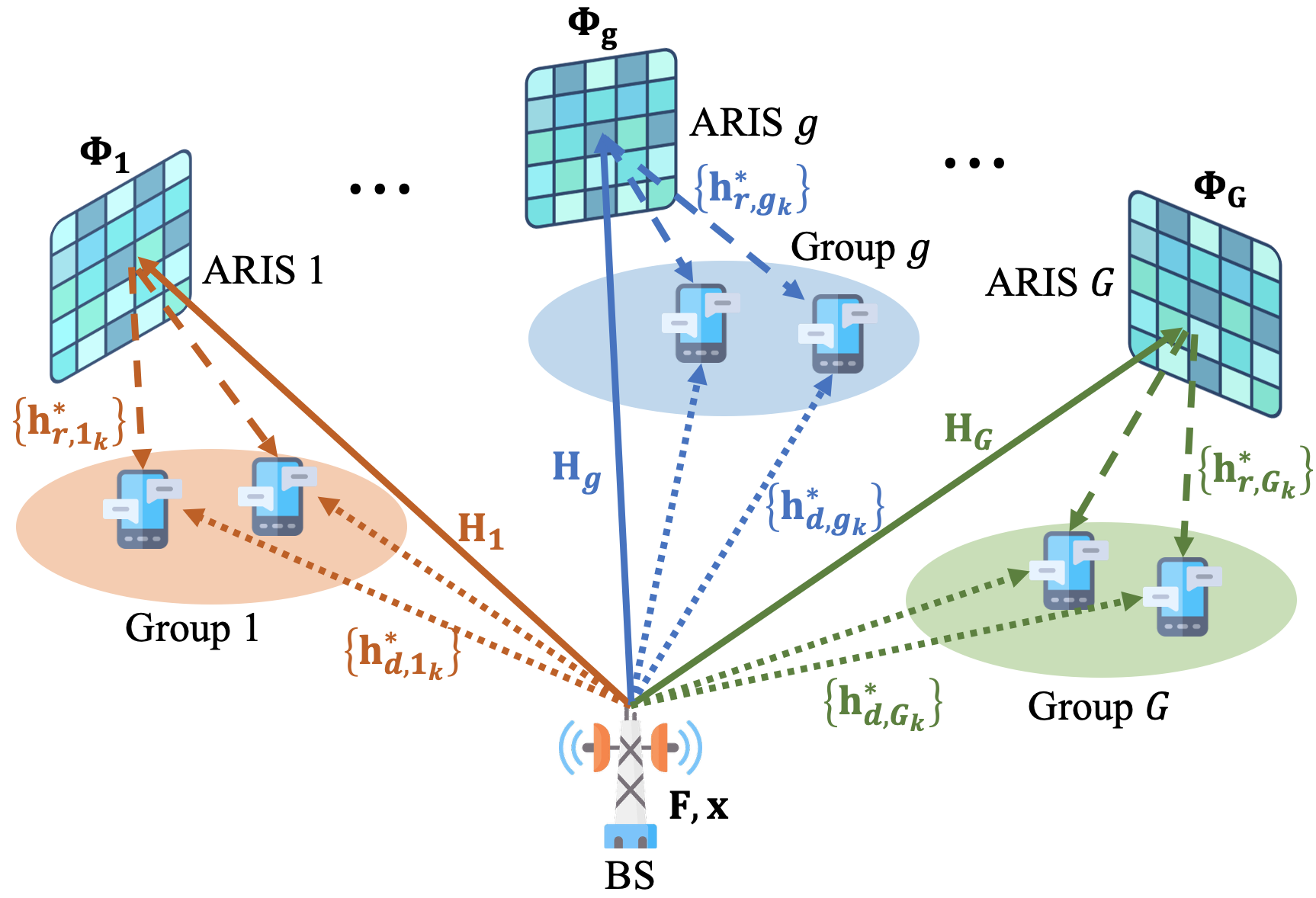}
		\caption{Multi-group multicasting system utilizing $G$ ARIS.}
		\label{fig_over}
	\end{center}
\end{figure}

As illustrated in Fig.~\ref{fig_over}, we consider a downlink multi-group multicasting system assisted by $G$ distributed ARISs. A BS equipped with $N$ antennas serves $K$ single-antenna users partitioned into $G$ multicast groups according to their locations. Let $\mathcal{G}_g$ denote the set of users in group $g$, where $|\mathcal{G}_g| = K_g~(\sum_{g=1}^{G} K_g = K)$. Since users in the same group request a common message, the BS transmits one multicast stream to each group, while different groups receive independent streams. To provide group-specific propagation enhancement, an $M_g$-elements ARIS is deployed to group $g$. 

For notational convenience, we denote the $k$th user in group $g$ by $g_k$, where $k \in \{1,\cdots,K_g\}$. The transmitted signal at the BS is given by $\mathbf{x}=\sum_{g=1}^{G} \mathbf{f}_g s_g$, where $\mathbf{f}_g \in \mathbb{C}^{N \times 1}$ is the beamforming vector for group $g$, and $s_g \in \mathbb{C}$ is the corresponding multicast symbol satisfying $\mathbb{E}[|s_g|^2] = 1$. Defining the beamforming matrix as $\mathbf{F} \triangleq [\mathbf{f}_1 \cdots \mathbf{f}_G] \in \mathbb{C}^{N \times G}$, the BS transmit power constraint is written as $\mathrm{tr}(\mathbf{F}^* \mathbf{F}) \le P_{\mathrm T}$, where $P_{\mathrm T}$ denotes the maximum BS transmit power. The reflection matrix of the $g$th ARIS is modeled as $\mathbf{\Phi}_g \triangleq \mathrm{diag}(\boldsymbol{\phi}_g)$, where $\boldsymbol{\phi}_g = [\phi_{g,1}\cdots\phi_{g,M_g}]^{\mathrm T} \in \mathbb{C}^{M_g \times 1}$. Each reflection coefficient is expressed as $\phi_{g,m}=a_{g,m} e^{j\theta_{g,m}}~( m = 1,\cdots,M_g)$, where $a_{g,m} \in [0, a_{g,\max}],~\theta_{g,m} \in [0,2\pi)~(\forall g,m)$.

Due to the geographical deployment of the distributed ARISs, we assume that the users in group $g$ are primarily assisted by the $g$th ARIS, while the reflected signals via the other ARISs are negligible because of the severe large-scale path loss~\cite{MMM, DRLaris, maris11, maris22}. Under this group-specific reflection model, the received signal at user $g_k$ is given by
\begin{equation}
\begin{aligned}
y_{g_k}
&=
\left(
\mathbf{h}_{d,g_k}^*
+
\mathbf{h}_{r,g_k}^* \mathbf{\Phi}_g \mathbf{H}_g
\right)\sum_{g=1}^{G} \mathbf{f}_{g} s_{g}
+
\mathbf{h}_{r,g_k}^* \mathbf{\Phi}_g \mathbf{z}_{a,g}
+
n_{g_k},
\end{aligned}
\label{eq_received_signal}
\end{equation}
where $\mathbf{h}_{d,g_k}^* \in \mathbb{C}^{1 \times N}$ denotes the direct BS-to-user channel, $\mathbf{h}_{r,g_k}^* \in \mathbb{C}^{1 \times M_g}$ denotes the ARIS-to-user channel, $\mathbf{H}_g \in \mathbb{C}^{M_g \times N}$ denotes the BS-to-ARIS channel, and $\mathbf{z}_{a,g}\sim\mathcal{CN}(\mathbf{0}, \sigma_{a,g}^2 \mathbf{I}_{M_g})$ models the amplified noise introduced by the active reflection circuitry of the $g$th ARIS, and $n_{g_k} \sim \mathcal{CN}(0,\sigma_{g_k}^2)$ is the additive receiver noise. Define the effective channel of user $g_k$ as $\mathbf{h}_{g_k}^*
\triangleq
\mathbf{h}_{d,g_k}^*
+
\mathbf{h}_{r,g_k}^* \mathbf{\Phi}_g \mathbf{H}_g$. Then,~\eqref{eq_received_signal} can be rewritten as
\begin{equation}
\begin{aligned}
y_{g_k}
&=
\mathbf{h}_{g_k}^*\mathbf{f}_g s_g
+
\sum_{g' \neq g} \mathbf{h}_{g_k}^*\mathbf{f}_{g'} s_{g'}
+
\mathbf{h}_{r,g_k}^* \mathbf{\Phi}_g \mathbf{z}_{a,g}
+
n_{g_k},
\end{aligned}
\label{eq_received_signal_effective}
\end{equation}
where the first term is the desired multicast signal, the second term corresponds to the inter-group interference, and the remaining terms represent the amplified ARIS noise and the receiver thermal noise, respectively.

Accordingly, the SINR at user $g_k$ is given by
\begin{equation}
\mathrm{SINR}_{g_k}
=
\frac{
|\mathbf{h}_{g_k}^*\mathbf{f}_g|^2
}{
\sum_{g' \neq g} |\mathbf{h}_{g_k}^*\mathbf{f}_{g'}|^2
+
\sigma_{a,g}^2 \|\mathbf{h}_{r,g_k}^*\mathbf{\Phi}_g\|_2^2
+
\sigma_{g_k}^2
}.
\label{eq_user_sinr}
\end{equation}
Since all users in the same group decode the same multicast stream, the achievable rate of user $g_k$ is $R_{g_k}=\log_2\left(1+\mathrm{SINR}_{g_k}\right)$, and the multicast rate of group $g$ is determined by the worst-user in the group: $R_g=\min_{g_k \in \mathcal{G}_g} R_{g_k}$. Therefore, the sum-rate of the considered system is given by
\begin{equation}
R_{\mathrm{sum}}
=
\sum_{g=1}^{G} R_g
=
\sum_{g=1}^{G} \min_{g_k \in \mathcal{G}_g} R_{g_k}.
\label{eq_sum_rate}
\end{equation}

Different from PRIS, ARIS not only controls the effective cascaded channel but also actively amplifies the incident signal and noise. Therefore, its reflected signal power must be properly constrained. Specifically, the output signal of the $g$th ARIS is $\mathbf{s}_{A,g}
=
\mathbf{\Phi}_g
\left(
\mathbf{H}_g \mathbf{x}
+
\mathbf{z}_{a,g}
\right)$, and the corresponding ARIS transmit power is given by $\mathbb{E}\left[\|\mathbf{s}_{A,g}\|_2^2\right]
\le
P_{A,g}$, where $P_{A,g}$ denotes the maximum available power budget of the $g$th ARIS, which can be rewritten as
\begin{equation}
\begin{aligned}
\mathbb{E}\left[\|\mathbf{s}_{A,g}\|_2^2\right]
&=
\mathbb{E}
\left[
\left\|
\mathbf{\Phi}_g
\left(
\mathbf{H}_g \mathbf{x}
+
\mathbf{z}_{a,g}
\right)
\right\|_2^2
\right] \\
&=
\mathrm{tr}
\left(
\mathbf{\Phi}_g
\left(
\mathbf{H}_g \mathbf{F}\mathbf{F}^*\mathbf{H}_g^*
+
\sigma_{a,g}^2 \mathbf{I}_{M_g}
\right)
\mathbf{\Phi}_g^*
\right)
\le P_{A,g}.
\end{aligned}
\label{eq_aris_power_constraint}
\end{equation}
Throughout this paper, we assume that the BS has perfect CSI of all direct and reflected links, namely, $\{\mathbf{h}_{d,g_k}, \mathbf{h}_{r,g_k}, \mathbf{H}_g\}~(\forall g, k)$~\cite{ACE1, ACE2, aris5, MMM}. This assumption allows us to focus on the beamforming and ARIS design itself and clearly reveal the impact of active reflection on multi-group multicasting performance.

%\subsection{Problem Formulation}
Our goal is to jointly optimize $\mathbf{F}$ and $\{\mathbf{\Phi}_g\}_{g=1}^{G}$ so as to maximize the sum-rate of the multi-group multicasting system. The design problem is formulated as
\begin{equation}
\begin{aligned}
&\max_{\mathbf{F},\{\mathbf{\Phi}_g\}_{g=1}^{G}} \sum_{g=1}^{G}
\min_{g_k \in \mathcal{G}_g}
\log_2\left(1+\mathrm{SINR}_{g_k}\right)
\\
\text{s.t.}~
&
\mathrm{tr}(\mathbf{F}^*\mathbf{F})
%\le P_{\mathrm T},~0 \le a_{g,m} \le a_{g,\max}~( \forall g,m),~\eqref{eq_aris_power_constraint}.
\le P_{\mathrm T},~0 \le |\phi_{g,m}| \le a_{g,\max}~( \forall g,m),~\eqref{eq_aris_power_constraint}.
%\\
%&
%\mathrm{tr}
%\left(
%\mathbf{\Phi}_g
%\left(
%\mathbf{H}_g \mathbf{F}\mathbf{F}^*\mathbf{H}_g^*
%+
%\sigma_{a,g}^2 \mathbf{I}_{M_g}
%\right)
%\mathbf{\Phi}_g^*
%\right)
%\le
%P_{A,g}~( \forall g).
\end{aligned}
\label{eq_original_problem}
\end{equation}
Problem~\eqref{eq_original_problem} is highly non-convex due to the bilinear coupling of ${\mathbf{h}_{g_k}}$ with variables, the minimum operator in the group rate, and the fractional SINR expression involving ARIS-amplified noise that explicitly depends on $\mathbf{\Phi}_g$. Therefore, we adopt an AO framework, where $\mathbf F$ and $\{\mathbf\Phi_g\}_{g=1}^{G}$ are alternately optimized while keeping the other variables fixed.

\section{Proposed BD-A Framework}
\label{sec:bd}
In this section, we develop a BD-A framework. The key idea is to suppress the inter-group interference through BD at the BS~\cite{MMM, lmmvt}, and then optimize each ARIS to maximize the worst-user SINR of its corresponding group. Different from the PRIS setting~\cite{MMM}, however, the ARIS update must explicitly account for the amplified ARIS-noise term as well as the per-ARIS output-power constraint.
\subsection{BD-Based Beamforming for Fixed $\{\mathbf\Phi_g\}_{g=1}^G$}
Assume that $\{\mathbf\Phi_g\}_{g=1}^G$ are fixed. Then, for group $g$, define the stacked effective channel matrix of its own users as $\mathbf H_{\mathrm{tot},g}
\triangleq
\left[
\mathbf h_{g_1} \cdots \mathbf h_{g_{K_g}}
\right]^*
\in\mathbb C^{K_g\times N}$, and the stacked effective channel matrix of all users not belonging to group $g$ as
\begin{equation}
\breve{\mathbf H}_{\mathrm{tot},g}
\triangleq
\left[
\mathbf H_{\mathrm{tot},1}^* 
\cdots 
\mathbf H_{\mathrm{tot},g-1}^*
\mathbf H_{\mathrm{tot},g+1}^*
\cdots
\mathbf H_{\mathrm{tot},G}^*
\right]^*.
%\in\mathbb C^{(K-K_g)\times N}.
\label{eq_Htot_bar_g}
\end{equation}
Applying the singular value decomposition (SVD) to $\breve{\mathbf H}_{\mathrm{tot},g}$:
\begin{equation}
\breve{\mathbf H}_{\mathrm{tot},g}=\breve{\mathbf U}_g
\breve{\mathbf \Sigma}_g
\breve{\mathbf V}_g^*=\breve{\mathbf U}_g
\breve{\mathbf \Sigma}_g
\left[
\breve{\mathbf V}_g^{(1)}~ \breve{\mathbf V}_g^{(0)}
\right]^*,
\label{eq_svd_bd}
\end{equation}
where the columns of $\breve{\mathbf V}_g^{(0)}\in\mathbb C^{N\times(N-\breve r_g)}$ span the null-space of $\breve{\mathbf H}_{\mathrm{tot},g}$ with $\breve r_g=\mathrm{rank}(\breve{\mathbf H}_{\mathrm{tot},g})$. Hence $\breve{\mathbf H}_{\mathrm{tot},g}\breve{\mathbf V}_g^{(0)}=\mathbf 0$, which guarantees that any beamformer lying in the column space of $\breve{\mathbf V}_g^{(0)}$ does not create inter-group interference to the users outside group $g$.

Using this null-space basis, we define the equivalent intra-group channel as $\mathbf H_{\mathrm{eq},g}
\triangleq
\mathbf H_{\mathrm{tot},g}\breve{\mathbf V}_g^{(0)}
\in\mathbb C^{K_g\times(N-\breve r_g)}$. Herein, to ensure the existence of $\mathbf H_{\mathrm{eq},g}$, data transmission to group $g$ is feasible only if the null-space of $\mathbf H_{\mathrm{tot},g}$ is nontrivial. This leads to the necessary condition $N > \breve{r}_g$, which in turn imposes a limit on $K$ that can be simultaneously supported. Then, the BD beamformer for group $g$ is constructed as
\begin{equation}
\mathbf f_g^{\mathrm{BD}}
=
\sqrt{p_g}
\breve{\mathbf V}_g^{(0)}\mathbf m_g,
\label{eq_fg_bd}
\end{equation}
where $\mathbf m_g\in\mathbb C^{(N-\breve r_g)\times1}$ is selected as the unit-norm principal eigenvector of $\mathbf H_{\mathrm{eq},g}^*\mathbf H_{\mathrm{eq},g}$, and $p_g\ge 0$ denotes the transmit power allocated to group $g$. {For simplicity, we assume uniform power allocation across groups~\cite{MMM}, where the more general case with non-uniform power allocation can also be possible.}

Stacking all beamformers, the BD beamforming matrix is written as $\mathbf F_{\mathrm{BD}}=\left[
\mathbf f_1^{\mathrm{BD}} \cdots \mathbf f_G^{\mathrm{BD}}\right]$, which, by construction, eliminates the inter-group interference: $\mathbf h_{g_k}^*\mathbf f_{g'}^{\mathrm{BD}}=0~(\forall g'\neq g)$. Therefore, for fixed $\{\mathbf\Phi_g\}$, the SNR of user $g_k$ reduces to
\begin{equation}
\mathrm{SNR}_{g_k}^{\mathrm{BD}}
=
\frac{
|\mathbf h_{g_k}^*\mathbf f_g^{\mathrm{BD}}|^2
}{
\sigma_{a,g}^2\|\mathbf h_{r,g_k}^*\mathbf\Phi_g\|_2^2+\sigma_{g_k}^2
}.
\label{eq_sinr_bd}
\end{equation}

\subsection{SDR-Based Design of $\{\mathbf\Phi_g\}_{g=1}^G$ for Fixed $\mathbf F_{\mathrm{BD}}$}
For fixed $\mathbf F_{\mathrm{BD}}$, the $g$th ARIS only affects the users in group $g$. Hence, the ARIS design can be performed independently for each group. We maximize the worst-user SNR of group $g$: %namely,
\begin{equation}
\max_{\mathbf\Phi_g} \min_{k=1,\cdots,K_g} \mathrm{SNR}_{g_k}^{\mathrm{BD}}.
\label{eq_phi_group_obj0}
\end{equation}
From~\eqref{eq_sinr_bd}, the useful signal term of user $g_k$ can be written as
\begin{equation}
\mathbf h_{g_k}^*\mathbf f_g^{\mathrm{BD}}=\mathbf h_{d,g_k}^*\mathbf f_g^{\mathrm{BD}}+\mathbf h_{r,g_k}^*\mathbf\Phi_g\mathbf H_g\mathbf f_g^{\mathrm{BD}}.
\label{eq_signal_expand_phi}
\end{equation}
Define $d_{g_k}\triangleq\mathbf h_{d,g_k}^*\mathbf f_g^{\mathrm{BD}},
~
\mathbf c_{g_k}
\triangleq
\mathrm{diag}(\mathbf h_{r,g_k}^*)\mathbf H_g\mathbf f_g^{\mathrm{BD}}
\in\mathbb C^{M_g\times1}$. Then $\mathbf h_{g_k}^*\mathbf f_g^{\mathrm{BD}}=d_{g_k}+\boldsymbol\phi_g^*\mathbf c_{g_k}$ holds, and the amplified ARIS-noise term satisfies
\begin{equation}
\|\mathbf h_{r,g_k}^*\mathbf\Phi_g\|_2^2=\boldsymbol\phi_g^*
\mathbf D_{g_k}
\boldsymbol\phi_g, \mathbf D_{g_k}
\triangleq
\mathrm{diag}\left(
|h_{r,g_k,1}|^2,\cdots,|h_{r,g_k,M_g}|^2
\right).
\label{eq_noise_quad_phi}
\end{equation}
Hence, the group $g$ ARIS design problem is formulated as
\begin{equation}
\begin{aligned}
&\max_{\boldsymbol\phi_g}~
\min_{k=1,\cdots,K_g}
\frac{
|d_{g_k}+\boldsymbol\phi_g^*\mathbf c_{g_k}|^2
}{
\sigma_{a,g}^2\boldsymbol\phi_g^*\mathbf D_{g_k}\boldsymbol\phi_g+\sigma_{g_k}^2
}
\\
\text{s.t.}~
&
0\le |\phi_{g,m}|\le a_{g,\max}~( \forall m),~\eqref{eq_aris_power_constraint}|_{\mathbf F=\mathbf F_{\mathrm{BD}}}.
%\\
%&
%\mathrm{tr}
%\left(
%\mathbf\Phi_g
%\left(
%\mathbf H_g\mathbf F_{\mathrm{BD}}\mathbf F_{\mathrm{BD}}^*\mathbf H_g^*
%+
%\sigma_{a,g}^2\mathbf I_{M_g}
%\right)
%\mathbf\Phi_g^*
%\right)
%\le P_{A,g}.
\end{aligned}
\label{eq_phi_group_problem}
\end{equation}
Problem~\eqref{eq_phi_group_problem} is still highly non-convex due to the fractional worst-user objective and the coupling of $\boldsymbol\phi_g$ in both the numerator and the denominator. To handle~\eqref{eq_phi_group_problem}, we introduce an auxiliary variable $\tau_g$ representing the minimum SINR achieved by the users in group $g$. Then,~\eqref{eq_phi_group_problem} can be equivalently rewritten in epigraph form as
\begin{equation}
\begin{aligned}
&\max_{\boldsymbol\phi_g,\tau_g}~
 \tau_g
\\
\text{s.t.}~
&
|d_{g_k}+\boldsymbol\phi_g^*\mathbf c_{g_k}|^2
\ge
\tau_g
\left(
\sigma_{a,g}^2\boldsymbol\phi_g^*\mathbf D_{g_k}\boldsymbol\phi_g+\sigma_{g_k}^2
\right)~ (\forall k),
\\&
0\le |\phi_{g,m}|\le a_{g,\max}~( \forall m),~\eqref{eq_aris_power_constraint}|_{\mathbf F=\mathbf F_{\mathrm{BD}}}.
%\\
%&
%\mathrm{tr}
%\left(
%\mathbf\Phi_g
%\left(
%\mathbf H_g\mathbf F_{\mathrm{BD}}\mathbf F_{\mathrm{BD}}^*\mathbf H_g^*
%+
%\sigma_{a,g}^2\mathbf I_{M_g}
%\right)
%\mathbf\Phi_g^*
%\right)
%\le P_{A,g}.
\end{aligned}
\label{eq_phi_tau_problem}
\end{equation}
To homogenize the quadratic terms, define the augmented vector $\bar{\boldsymbol\phi}_g
\triangleq
\begin{bmatrix}
\boldsymbol\phi_g\\
1
\end{bmatrix}
\in\mathbb C^{(M_g+1)\times1}$, and for each user $g_k$, define $\mathbf Q_{g_k}
\triangleq
\begin{bmatrix}
\mathbf c_{g_k}\mathbf c_{g_k}^* & \mathbf c_{g_k}d_{g_k}^*\\
d_{g_k}\mathbf c_{g_k}^* & |d_{g_k}|^2
\end{bmatrix},
~
\bar{\mathbf D}_{g_k}
\triangleq
\begin{bmatrix}
\mathbf D_{g_k} & \mathbf 0\\
\mathbf 0^* & 0
\end{bmatrix}$. Then, the SINR constraints in~\eqref{eq_phi_tau_problem} become
\begin{equation}
\bar{\boldsymbol\phi}_g^*
\mathbf Q_{g_k}
\bar{\boldsymbol\phi}_g
\ge
\tau_g
\left(
\sigma_{a,g}^2
\bar{\boldsymbol\phi}_g^*
\bar{\mathbf D}_{g_k}
\bar{\boldsymbol\phi}_g
+
\sigma_{g_k}^2
\right)~ (\forall k).
\label{eq_tau_constraint_quad}
\end{equation}
Next, define $\mathbf S_g
\triangleq
\mathbf H_g\mathbf F_{\mathrm{BD}}\mathbf F_{\mathrm{BD}}^*\mathbf H_g^*
+
\sigma_{a,g}^2\mathbf I_{M_g},~\mathbf P_g
\triangleq
\mathrm{diag}\big([\mathbf S_g]_{1,1},\cdots,[\mathbf S_g]_{M_g,M_g}\big)$, so that the ARIS power constraint in~\eqref{eq_phi_tau_problem} becomes $\boldsymbol\phi_g^*\mathbf P_g\boldsymbol\phi_g\le P_{A,g}$, and the amplitude constraints in~\eqref{eq_phi_tau_problem} are equivalently written as $|\phi_{g,m}|^2\le a_{g,\max}^2~ (\forall m)$. Now define the lifted matrix $\mathbf X_g
\triangleq
\bar{\boldsymbol\phi}_g\bar{\boldsymbol\phi}_g^*\succeq \mathbf 0~(\mathrm{rank}(\mathbf X_g)=1)$. Using $\mathbf X_g$,~\eqref{eq_phi_tau_problem} equivalently becomes:
\begin{equation}
\begin{aligned}
&\max_{\mathbf X_g,\tau_g}~ \tau_g
\\
\text{s.t.}~
&
\mathrm{tr}(\mathbf Q_{g_k}\mathbf X_g)
\ge
\tau_g
\left(
\sigma_{a,g}^2\mathrm{tr}(\bar{\mathbf D}_{g_k}\mathbf X_g)
+
\sigma_{g_k}^2
\right)~ (\forall k),
\\
&
\mathrm{tr}(\bar{\mathbf P}_g\mathbf X_g)\le P_{A,g},~\mathbf X_g\succeq \mathbf 0,~ \mathrm{rank}(\mathbf X_g)=1,
\\
&
[\mathbf X_g]_{m,m}\le a_{g,\max}^2~(\forall m),~[\mathbf X_g]_{M_g+1,M_g+1}=1,
\end{aligned}
\label{eq_tau_rank1_problem}
\end{equation}
where $\bar{\mathbf P}_g
\triangleq
\begin{bmatrix}
\mathbf P_g & \mathbf 0\\
\mathbf 0^* & 0
\end{bmatrix}$. The rank-one constraint is the main source of non-convexity in~\eqref{eq_tau_rank1_problem}. By dropping it, we obtain the SDR of the group-$g$ ARIS design problem, 
%\begin{equation}
%\begin{aligned}
%&\max_{\mathbf X_g,\tau_g}~ \tau_g
%\\
%\text{s.t.}~
%&
%\mathrm{tr}(\mathbf Q_{g_k}\mathbf X_g)
%\ge
%\tau_g
%\left(
%\sigma_{a,g}^2\mathrm{tr}(\bar{\mathbf D}_{g_k}\mathbf X_g)
%+
%\sigma_{g_k}^2
%\right)~ (\forall k),
%\\
%&
%\mathrm{tr}(\bar{\mathbf P}_g\mathbf X_g)\le P_{A,g},~[\mathbf X_g]_{M_g+1,M_g+1}=1,
%~
%\mathbf X_g\succeq \mathbf 0.
%\\
%&
%[\mathbf X_g]_{m,m}\le a_{g,\max}^2~ (\forall m).
%\end{aligned}
%\label{eq_tau_sdr_problem}
%\end{equation}
which provides a lifted semidefinite relaxation of~\eqref{eq_phi_group_obj0}. Due to the bilinear coupling between $\mathbf X_g$ and $\tau_g$ in the SINR constraints, it is not jointly convex in $(\mathbf X_g,\tau_g)$. Nevertheless, for any fixed $\tau_g$, the feasible set of $\mathbf X_g$ is defined by a set of linear matrix inequalities (LMIs) and convex quadratic constraints, and is therefore convex and can be solved by CVX~\cite{boyd}. Moreover, the feasibility set is monotonically non-increasing with respect to $\tau_g$, i.e., if a given $\tau_g$ is feasible, then any $\tilde{\tau}_g \le \tau_g$ is also feasible. As a result, it can be efficiently solved via a bisection search over $\tau_g$, where each feasibility check reduces to solving the following convex semidefinite programming (SDP):
\begin{equation}
\begin{aligned}
&\text{find}~
 \mathbf X_g
\\
\text{s.t.}~
&
\mathrm{tr}(\mathbf Q_{g_k}\mathbf X_g)
\ge
\tau_g
\left(
\sigma_{a,g}^2\mathrm{tr}(\bar{\mathbf D}_{g_k}\mathbf X_g)
+
\sigma_{g_k}^2
\right)~(\forall k),
\\
&
\mathrm{tr}(\bar{\mathbf P}_g\mathbf X_g)\le P_{A,g},~[\mathbf X_g]_{M_g+1,M_g+1}=1,~\mathbf X_g\succeq \mathbf 0,
\\
&
[\mathbf X_g]_{m,m}\le a_{g,\max}^2~(\forall m).
\end{aligned}
\label{eq_sdr_relaxed}
\end{equation}
Let $\mathbf X_g^\star$ denote the optimal solution. If $\mathrm{rank}(\mathbf X_g^\star)=1$, then the optimal ARIS coefficient vector $\boldsymbol\phi_g^\star$ can be directly recovered via eigenvalue decomposition. Otherwise, when $\mathbf X_g^\star$ is of higher rank, Gaussian randomization can be employed to generate candidate rank-one solutions~\cite{sdr}, among which the one yielding the largest feasible $\tau_g$ is selected.

\begin{algorithm}[t]
\caption{Proposed BD-A Framework}
\label{alg:bd_ao_aris}
\begin{algorithmic}[1]
%\State \textbf{Input:} $\{\mathbf h_{d,g_k},\mathbf h_{r,g_k},\mathbf H_g\}$, $P_{\mathrm T}$, $\{P_{A,g}\}$, $\{a_{g,\max}\}$, $\epsilon_{\mathrm{AO}}\ll1$, $\epsilon_{\mathrm{bis}}\ll1$.
\State \textbf{Initialize:} Feasible $\{\mathbf\Phi_g^{(0)}\}_{g=1}^G$, $i\leftarrow0$, and compute $R_{\mathrm{sum}}^{(0)}$.

\Repeat
    \State $i \leftarrow i+1$
    \Statex \textbf{BD beamforming update:} For each $g=1,\cdots,G$:
        \State Compute $\{\mathbf h_{g_k}^*\}~(\forall k)$ and construct $\mathbf H_{\mathrm{tot},g}$ and $\breve{\mathbf H}_{\mathrm{tot},g}$.
        \State Obtain $\breve{\mathbf V}_g^{(0)}$ from the SVD of $\breve{\mathbf H}_{\mathrm{tot},g}$.
        \State Form $\mathbf H_{\mathrm{eq},g}=\mathbf H_{\mathrm{tot},g}\breve{\mathbf V}_g^{(0)}$.
        \State Set $\mathbf m_g$ as the principal eigenvector of $\mathbf H_{\mathrm{eq},g}^*\mathbf H_{\mathrm{eq},g}$.
        \State Update $        \mathbf f_g^{\mathrm{BD},(i)}
        =
        \sqrt{p_g} \breve{\mathbf V}_g^{(0)}\mathbf m_g$ and stack $\mathbf F_{\mathrm{BD}}^{(i)}$%=    [\mathbf f_1^{\mathrm{BD},(i)}\cdots \mathbf f_G^{\mathrm{BD},(i)}]$.

    \Statex \textbf{ARIS update:} For each $g=1,\cdots,G$:
        \State Compute $\{d_{g_k}\}, \{\mathbf c_{g_k}\}~(\forall k)$.
        \State Construct $\mathbf D_{g_k}$, $\mathbf Q_{g_k}$, $\bar{\mathbf D}_{g_k}$, $\mathbf S_g$, $\mathbf P_g$, and $\bar{\mathbf P}_g$.
        \State Initialize lower- and upper-bounds $\tau_g^{\mathrm{L}}$ and $\tau_g^{\mathrm{U}}$.
        \While{$\tau_g^{\mathrm{U}}-\tau_g^{\mathrm{L}}>\epsilon_{\mathrm{bis}}$}
            \State Set $\tau_g=\frac{\tau_g^{\mathrm{L}}+\tau_g^{\mathrm{U}}}{2}$ and solve~\eqref{eq_sdr_relaxed}.
            \If{\eqref{eq_sdr_relaxed} is feasible}%the SDP is feasible}
                \State $\tau_g^{\mathrm{L}}\leftarrow \tau_g$ and save the feasible solution $\mathbf X_g$.
            \Else
                \State $\tau_g^{\mathrm{U}}\leftarrow \tau_g$.
            \EndIf
        \EndWhile
        \State Let $\mathbf X_g^\star$ be the final feasible solution.
        \If{$\mathrm{rank}(\mathbf X_g^\star)=1$}
            \State Recover $\bar{\boldsymbol\phi}_g^\star$ from the principal eigenvector of $\mathbf X_g^\star$.
        \Else
            \State Recover $\bar{\boldsymbol\phi}_g^\star$ by applying Gaussian randomization.
        \EndIf
        \State Extract $\boldsymbol\phi_g^\star$ from $\bar{\boldsymbol\phi}_g^\star$ and set $        \mathbf\Phi_g^{(i)}=\mathrm{diag}(\boldsymbol\phi_g^\star)$.
    \State Compute $R_{\mathrm{sum}}^{(i)}$ from~\eqref{eq_sum_rate}.

\Until{$|R_{\mathrm{sum}}^{(i)}-R_{\mathrm{sum}}^{(i-1)}|\le \epsilon_{\mathrm{AO}}$}

\State \textbf{Output:}
$\mathbf F_{\mathrm{BD}}^{(i)}$ and $\{\mathbf\Phi_g^{(i)}\}_{g=1}^G$.
\end{algorithmic}
\end{algorithm}

\subsection{Overall AO Framework and Complexity Discussion}
The overall procedure of the proposed BD-A framework is summarized in Algorithm~\ref{alg:bd_ao_aris}. %Starting from a feasible initialization of $\{\mathbf\Phi_g\}_{g=1}^G$, the algorithm alternately updates $\mathbf F_{\mathrm{BD}}$ and $\{\mathbf\Phi_g\}_{g=1}^G$. These two steps are repeated until the increment of $R_{\rm sum}$ becomes smaller than a prescribed threshold $\epsilon_{\mathrm{AO}}$.
We evaluate the convergence behavior of the proposed framework numerically in Section~\ref{sec:num}.
%Since the BD beamforming step and the ARIS update step are both carried out with respect to fixed values of the other block variables, the objective value is non-decreasing across AO iterations. Moreover, the achievable sum-rate is upper-bounded due to the finite transmit-power and ARIS-power constraints. Therefore, the proposed framework is guaranteed to converge to a stationary point.
The computational complexity of the proposed BD-A framework is mainly determined by the BD beamforming update and the SDR-based ARIS update.
\subsubsection{BD Beamforming Update}
For each group $g$, the BD beamformer is constructed by computing the null-space of $\breve{\mathbf H}_{\mathrm{tot},g}\in\mathbb C^{(K-K_g)\times N}$ via SVD. The corresponding complexity is on the order of $\mathcal O\big(N^2(K-K_g)\big)$. After obtaining the null-space basis, an eigenvalue decomposition of $\mathbf H_{\mathrm{eq},g}^*\mathbf H_{\mathrm{eq},g}\in\mathbb C^{(N-\breve r_g)\times(N-\breve r_g)}$ is required to determine $\mathbf m_g$, whose complexity scales as $\mathcal O(N^3)$. Therefore, the total complexity over all groups is given by $
\mathcal O\left(
G N^3 + N^2\sum_{g=1}^{G}(K-K_g)
\right)$.
\subsubsection{ARIS Update}
For each group $g$, the ARIS design is obtained by solving~\eqref{eq_sdr_relaxed} through a bisection search over $\tau_g$. Let $I_{g,\mathrm{bis}}$ denote the number of bisection iterations for group $g$. For a fixed $\tau_g$, the feasibility check is an SDP with $\mathbf X_g\in\mathbb C^{(M_g+1)\times(M_g+1)}$ and $K_g+M_g+2$ linear constraints. Following the standard interior-point method~\cite{boyd} and the assumption with $M_g\gg K_g$~\cite{MMM}, the worst-case complexity of each feasibility check is $\mathcal O(M_g^{3.5})$. Hence, the total complexity of the ARIS update for group $g$ is $\mathcal O\left(I_{g,\mathrm{bis}}M_g^{3.5}\right)$, and the summation yields $
\mathcal O\left(
\sum_{g=1}^{G}
I_{g,\mathrm{bis}}M_g^{3.5}
\right)$.
\subsubsection{Overall Complexity}
Let $I_{\mathrm{AO}}$ denote the number of outer AO iterations. Then the overall computational complexity of the proposed BD-A framework is given by
\begin{equation}
\mathcal O\left(
I_{\mathrm{AO}}
\left[G N^3+N^2\sum_{g=1}^{G}(K-K_g)+\sum_{g=1}^{G}
I_{g,\mathrm{bis}}M_g^{3.5}
\right]
\right).
\label{eq_complexity_total_revised}
\end{equation}
The above result shows that the overall complexity is dominated by the SDR-based ARIS update and SVD when $M_g$, $N$ and $K$ becomes large, respectively. Therefore, its computational burden becomes prohibitive for practical large-scale multiple-ARIS systems. This motivates the low-complexity MTZF-A design developed in the next section.

\section{Proposed MTZF-A Framework}
To address the complexity, we develop an MTZF-A framework by extending the MTZF design for PRIS in~\cite{MMM} to the considered distributed ARIS-assisted system. Unlike PRIS, ARISs reshape the cascaded channels while amplifying thermal noise under per-surface power constraints. Hence, the design must jointly balance inter-group interference suppression, intended-signal preservation, and noise control. Accordingly, we first construct the MTZF beamformer at the BS based on RC, and then optimize the ARIS coefficients by aggregating user-wise signal and noise effects within each group.

\subsection{RC-Based MTZF-A Beamforming}
While linear ZF beamforming is also widely used to suppress inter-user interference in multi-user (MU)-MIMO unicast systems~\cite{qosmm, lmmvt}, it cannot be directly applied to multi-group multicasting. This is because the users in the same group share a common data stream but experience different channels, making user-wise ZF infeasible.

To overcome this limitation, we construct an RC for each group $g$, enabling the application of linear ZF beamforming in the multicasting scenario~\cite{MMM}. Since users within the same group are geographically clustered, they exhibit similar large-scale fading and spatial correlation, governed by common propagation characteristics such as comparable distances, shared scattering environments~\cite{CE3, ACE2}, and similar angular signatures with respect to the BS and ARIS. As a result, their channel vectors lie in a similar subspace, allowing the group-wise behavior to be approximated by a single RC. This RC captures the dominant propagation features, enabling the BS to treat each group as an equivalent virtual user, thereby simplifying beamforming design while preserving effective interference suppression. It is defined as the arithmetic mean of the effective user channels in the same group:
\begin{equation}
\tilde{\mathbf{h}}_g^*
\triangleq
\frac{1}{K_g}
\sum_{k=1}^{K_g}
\mathbf{h}_{g_k}^*.
\label{eq_rc_definition}
\end{equation}
By substituting the definition of $\mathbf{h}_{g_k}^*$ into~\eqref{eq_rc_definition}, we obtain
\begin{equation}
\tilde{\mathbf{h}}_g^*
=
\frac{1}{K_g}
\sum_{k=1}^{K_g}
\left(
\mathbf{h}_{d,g_k}^*
+
\mathbf{h}_{r,g_k}^*\mathbf{\Phi}_g \mathbf{H}_g
\right) =
\tilde{\mathbf{h}}_{d,g}^*
+
\tilde{\mathbf{h}}_{r,g}^*\mathbf{\Phi}_g \mathbf{H}_g,
\label{eq_rc_decomposition}
\end{equation}
where $\tilde{\mathbf{h}}_{d,g}^*
\triangleq
\frac{1}{K_g}
\sum_{k=1}^{K_g}
\mathbf{h}_{d,g_k}^*$ and $\tilde{\mathbf{h}}_{r,g}^*
\triangleq
\frac{1}{K_g}
\sum_{k=1}^{K_g}
\mathbf{h}_{r,g_k}^*$. Finally, stacking all RCs, we define the RC matrix as $\tilde{\mathbf{H}}
\triangleq
\left[
\tilde{\mathbf{h}}_1 \cdots \tilde{\mathbf{h}}_G
\right]
\in
\mathbb{C}^{N \times G}$, and we construct $\mathbf F$ as~\cite{MMM}:
\begin{equation}
\mathbf{F}
=
\tilde{\mathbf{H}}
\left(
\tilde{\mathbf{H}}^* \tilde{\mathbf{H}}
\right)^{-1}
\mathbf{P}_{\rm MTZF}^{\frac{1}{2}},
\label{eq_amtzf_beamformer}
\end{equation}
where $\mathbf{P}_{\rm MTZF}=\mathrm{diag}(p_1,\cdots,p_G)$ denotes the power allocation matrix. The structure in~\eqref{eq_amtzf_beamformer} is the natural multicasting counterpart of the ZF beamformer, where the inter-group interference is suppressed based on the group-level RCs instead of the individual user channels. Although~\eqref{eq_amtzf_beamformer} involves a matrix inversion, its computational complexity remains significantly lower than that of the BD-based framework in Section~\ref{sec:bd}. This is because the inversion is performed on a $G \times G$ matrix, and in practice $G \ll N, K$~\cite{MMM, mmopt}. Furthermore,~\eqref{eq_amtzf_beamformer} holds when $N>G$ regardless of $K$. {Herein, for simplicity again, we adopt equal-power allocation~\cite{MMM}; Similar to previous settings, the extension to non-uniform power allocation can be straightforwardly handled.}

To reveal the structure of~\eqref{eq_amtzf_beamformer}, we follow the Neumann-series (NS)-based approximation~\cite{mmimozf, MMM} and define the normalized Gram matrix as $\mathbf{R}
\triangleq
\frac{1}{N}\tilde{\mathbf{H}}^* \tilde{\mathbf{H}}
\in \mathbb{C}^{G \times G}$. Then,~\eqref{eq_amtzf_beamformer} can be rewritten as $\mathbf{F}
=
\frac{1}{N}
\tilde{\mathbf{H}}
\mathbf{R}^{-1}
\mathbf{P}_{\rm MTZF}^{\frac{1}{2}}$. Next, let $\mathbf{D}\in\mathbb{C}^{G\times G}$ be a precondition matrix and define $\mathbf{E}
\triangleq
\mathbf{R}-\mathbf{D}$. If $\rho(\mathbf{D}^{-1}\mathbf{E})<1$, where $\rho(\cdot)$ denotes the spectral radius of the matrix, $\mathbf R^{-1}$ admits the following NS expansion~\cite{nsbok, mmimozf}: $\mathbf{R}^{-1}
=
\sum_{\ell=0}^{\infty}
(-\mathbf{D}^{-1}\mathbf{E})^\ell
\mathbf{D}^{-1}$. Substituting it into $\mathbf F$ gives
\begin{equation}
\mathbf{F}=\frac{1}{N}
\tilde{\mathbf{H}}
\left(
\sum_{\ell=0}^{\infty}
(-\mathbf{D}^{-1}\mathbf{E})^\ell
\mathbf{D}^{-1}
\right)
\mathbf{P}_{\rm MTZF}^{\frac{1}{2}}.
\label{eq_F_ns_full}
\end{equation}
To obtain a low-complexity approximation, we truncate~\eqref{eq_F_ns_full} to the first two terms~\cite{MMM, mmimozf}, i.e., $\mathbf{R}^{-1}\approx\mathbf{D}^{-1}-\mathbf{D}^{-1}\mathbf{E}\mathbf{D}^{-1}$. Then by utilizing $\mathbf{E}=\mathbf{R}-\mathbf{D}$, it becomes
\begin{equation}
\mathbf{R}^{-1}
\approx
\mathbf{D}^{-1}
-
\mathbf{D}^{-1}(\mathbf{R}-\mathbf{D})\mathbf{D}^{-1} =
2\mathbf{D}^{-1}
-
\mathbf{D}^{-1}\mathbf{R}\mathbf{D}^{-1}.
\label{eq_Rinv_simplified}
\end{equation}
Therefore,~\eqref{eq_F_ns_full} becomes
\begin{equation}
\mathbf{F}
\approx
\frac{1}{N}
\tilde{\mathbf{H}}
\left(
2\mathbf{D}^{-1}
-
\mathbf{D}^{-1}\mathbf{R}\mathbf{D}^{-1}
\right)
\mathbf{P}_{\rm MTZF}^{\frac{1}{2}}.
\label{eq_F_ns_approx1}
\end{equation}
To further simplify the expression, we adopt the diagonal NS (DNS) preconditioner, namely~\cite{mmimozf, MMM}: $\mathbf{D}\leftarrow\mathrm{diag}(\mathbf{R})
=
\frac{1}{N}
\mathrm{diag}
\left(
\|\tilde{\mathbf{h}}_1\|_2^2,\cdots,\|\tilde{\mathbf{h}}_G\|_2^2
\right)$, which provides an accurate approximation, particularly when the diagonal elements of $\mathbf R$ dominate~\cite{nsbok}. This condition is typically satisfied when the BS is equipped with a large number of antennas~\cite{ndp, scaleRIS}, which can be formalized by following lemma and corollary:
\begin{lemma}
For given $\mathbf R=[R_{ij}]$, assume that $R_{ii}>0~(\forall i)$. Then, $\rho(\mathbf D^{-1}\mathbf E)\le\max_{1\le i\le G}\sum_{j\neq i}\frac{|R_{ij}|}{R_{ii}}$. Hence, a sufficient condition for the convergence of the NS expansion is $\max_{1\le i\le G}
\sum_{j\neq i}\frac{|R_{ij}|}{R_{ii}}<1$.
\end{lemma}
\begin{proof}
$\mathbf D^{-1}\mathbf E$ has zero diagonal entries and off-diagonal entries given by $[\mathbf D^{-1}\mathbf E]_{ij}=\frac{R_{ij}}{R_{ii}}~( i\neq j)$. Therefore, by Gershgorin's disk theorem~\cite{matrix}, every eigenvalue $\lambda$ of $\mathbf D^{-1}\mathbf E$ satisfies $|\lambda|\le\max_i \sum_{j\neq i}\frac{|R_{ij}|}{R_{ii}}$, and the lemma follows.
\end{proof}
\begin{corollary}
When $\mathbf R=\frac{1}{N}\tilde{\mathbf H}^*\tilde{\mathbf H}$, since $R_{ii}=\frac{1}{N}\|\tilde{\mathbf h}_i\|_2^2$ and $R_{ij}=\frac{1}{N}\tilde{\mathbf h}_i^*\tilde{\mathbf h}_j$, it is sufficient that to satisfy $\rho(\mathbf D^{-1}\mathbf E)<1$: $\max_{1\le i\le G}
\sum_{j\neq i}
\frac{|\tilde{\mathbf h}_i^*\tilde{\mathbf h}_j|}
{\|\tilde{\mathbf h}_i\|_2^2}
<1$; commonly satisfied when the BS is equipped with a large number of antennas~\cite{ndp, scaleRIS}.
\label{corg}
\end{corollary}
 Then, by substituting $\mathbf D=\mathrm{diag}(\mathbf R)$ into~\eqref{eq_F_ns_approx1}, we obtain
\begin{equation}
\begin{aligned}
\mathbf{F}
\approx&
\left[
\frac{\tilde{\mathbf{h}}_1}{\|\tilde{\mathbf{h}}_1\|_2^2}\cdots
\frac{\tilde{\mathbf{h}}_G}{\|\tilde{\mathbf{h}}_G\|_2^2}
\right]\\
&\left(
2\mathbf{I}-\tilde{\mathbf{H}}^*\tilde{\mathbf{H}}
\mathrm{diag}
\left(
\frac{1}{\|\tilde{\mathbf{h}}_1\|_2^2},
\cdots,
\frac{1}{\|\tilde{\mathbf{h}}_G\|_2^2}
\right)
\right)
\mathbf{P}_{\rm MTZF}^{\frac{1}{2}},
\end{aligned}
\label{eq_F_ns_approx2}
\end{equation}
and equivalently, the $g$th beamforming vector becomes
\begin{equation}
\mathbf{f}_g
\approx
\sqrt{p_g}
\left(
\underbrace{\frac{\tilde{\mathbf{h}}_g}{\|\tilde{\mathbf{h}}_g\|_2^2}}_{(a)}
-
\underbrace{\sum_{g' \neq g}
\frac{
\tilde{\mathbf{h}}_{g'}
\tilde{\mathbf{h}}_{g'}^*
\tilde{\mathbf{h}}_g
}{
\|\tilde{\mathbf{h}}_{g'}\|_2^2
\|\tilde{\mathbf{h}}_g\|_2^2
}}_{(b)}
\right).
\label{eq_amtzf_structure}
\end{equation}
Same structure with MTZF for PRIS in~\cite{MMM},~\eqref{eq_amtzf_structure} provides useful physical insight into the proposed MTZF-A beamforming. The term~(a) corresponds to the intended transmission component aligned with the RC of group $g$. The term~(b) subtracts the projections of $\tilde{\mathbf{h}}_g$ onto the RCs of the other groups, thereby suppressing the inter-group interference. Hence,~\eqref{eq_amtzf_structure} reveals the role of MTZF-A as a low-complexity RC-domain ZF beamformer, where the desired signal enhancement (a) and inter-group interference suppression (b) are explicitly separated. At the same time,~(b) inevitably induces a loss in the intended signal power, which will be characterized and compensated through the ARIS design together with the active-noise later, which is the critical difference between MTZF-A and MTZF for PRIS~\cite{MMM}.
\subsection{User-Wise Loss and Active-Noise Characterization}
To characterize the impact of the proposed MTZF-A beamforming on the users in group $g$, we first apply $\mathbf h_{g_k}^*$ to~\eqref{eq_amtzf_structure}:
\begin{equation}
\mathbf h_{g_k} ^*\mathbf{f}_g
\approx
\sqrt{p_g}
\left(
\frac{\mathbf h_{g_k} ^*\tilde{\mathbf{h}}_g}{\|\tilde{\mathbf{h}}_g\|_2^2}
-
\sum_{g' \neq g}
\frac{
\mathbf h_{g_k} ^*\tilde{\mathbf{h}}_{g'} \tilde{\mathbf{h}}_{g'}^* \tilde{\mathbf{h}}_g
}{
\|\tilde{\mathbf{h}}_{g'}\|_2^2 \|\tilde{\mathbf{h}}_g\|_2^2
}
\right).
\label{eq_amtzf_structure_recall}
\end{equation}
From~\eqref{eq_amtzf_structure_recall}, the corresponding intended-signal loss experienced by user $g_k$ is defined as $
\ell_{g_k}^{\mathrm{sig}}
\triangleq
\sqrt{p_g}
\mathbf{h}_{g_k}^*
\left(
\sum_{g' \neq g}
\frac{
\tilde{\mathbf{h}}_{g'} \tilde{\mathbf{h}}_{g'}^* \tilde{\mathbf{h}}_g
}{
\|\tilde{\mathbf{h}}_{g'}\|_2^2 \|\tilde{\mathbf{h}}_g\|_2^2
}\right)$. Then, the total intended-signal loss of group $g$ is obtained by summing it over $\mathcal G_g$ as
\begin{equation}
\sum_{k=1}^{K_g} \ell_{g_k}^{\mathrm{sig}}
%=
%\sqrt{p_g}
%\sum_{k=1}^{K_g}
%\mathbf{h}_{g_k}^*
%\left(
%\sum_{g' \neq g}
%\frac{
%\tilde{\mathbf{h}}_{g'} \tilde{\mathbf{h}}_{g'}^* \tilde{\mathbf{h}}_g
%}{
%\|\tilde{\mathbf{h}}_{g'}\|_2^2 \|\tilde{\mathbf{h}}_g\|_2^2
%}
%\right)
%&=
%\sqrt{p_g}K_g
%\tilde{\mathbf{h}}_g^*
%\left(
%\sum_{g' \neq g}
%\frac{
%\tilde{\mathbf{h}}_{g'} \tilde{\mathbf{h}}_{g'}^*
%}{
%\|\tilde{\mathbf{h}}_{g'}\|_2^2
%}
%\right)
%\frac{\tilde{\mathbf{h}}_g}{\|\tilde{\mathbf{h}}_g\|_2^2}\\
=
\sqrt{p_g}K_g
\frac{
\tilde{\mathbf{h}}_g^* \mathbf{A}_g \tilde{\mathbf{h}}_g
}{
\|\tilde{\mathbf{h}}_g\|_2^2
},
\label{eq_group_loss_step1}
\end{equation}
where $\mathbf{A}_g
\triangleq
\sum_{g' \neq g}
\frac{
\tilde{\mathbf{h}}_{g'} \tilde{\mathbf{h}}_{g'}^*
}{
\|\tilde{\mathbf{h}}_{g'}\|_2^2
}\succeq \mathbf 0$, hence $\frac{\tilde{\mathbf h}_g^*\mathbf A_g\tilde{\mathbf h}_g}{\|\tilde{\mathbf h}_g\|_2^2}\ge0$.

Next, we characterize the active-noise by the $g$th ARIS. From~\eqref{eq_user_sinr}, the amplified ARIS-noise power observed at user $g_k$ is $\ell_{g_k}^{\mathrm{noise}}
\triangleq
\sigma_{a,g}^2
\left\|
\mathbf{h}_{r,g_k}^* \mathbf{\Phi}_g
\right\|_2^2$. By summing it over $\mathcal G_g$ gives
\begin{equation}
\sum_{k=1}^{K_g}\ell_{g_k}^{\mathrm{noise}}=\sigma_{a,g}^2
\sum_{k=1}^{K_g}
\left\|
\mathbf{h}_{r,g_k}^* \mathbf{\Phi}_g
\right\|_2^2=
\sigma_{a,g}^2
\mathrm{tr}
\left(
\mathbf{\Phi}_g \mathbf{\Phi}_g^*
\mathbf{R}_{r,g}\right),
\label{eq_group_noise_step1}
\end{equation}
where $\mathbf{R}_{r,g}
\triangleq
\sum_{k=1}^{K_g}
\mathbf{h}_{r,g_k}\mathbf{h}_{r,g_k}^*$ is the group-wise reflected-link covariance matrix. Equation~\eqref{eq_group_loss_step1} shows that the aggregate intended-signal loss admits the same RC-induced structure as in the MTZF design for PRIS~\cite{MMM}, whereas~\eqref{eq_group_noise_step1} reveals an additional covariance-dependent penalty term caused by active-noise amplification. Therefore, unlike the PRIS, the ARIS design should jointly account for both the RC-based signal-loss term and the covariance-based active-noise term.

\subsection{SINR-Inspired MTZF-A Design}
We now propose a novel ARIS design criterion directly from~\eqref{eq_user_sinr}. Based on~\eqref{eq_amtzf_structure}, we define $\mathbf q_g
\triangleq
\frac{\tilde{\mathbf h}_g}{\|\tilde{\mathbf h}_g\|_2^2},
~
\mathbf u_g
\triangleq
\sum_{g'\neq g}
\frac{
\tilde{\mathbf h}_{g'}\tilde{\mathbf h}_{g'}^*\tilde{\mathbf h}_g
}{
\|\tilde{\mathbf h}_{g'}\|_2^2\|\tilde{\mathbf h}_g\|_2^2
}$, and by substituting into~\eqref{eq_user_sinr}, it becomes
\begin{equation}
%\begin{aligned}
\mathrm{SINR}_{g_k}
%&\approx
%\frac{
%\left|\sqrt{p_g}
%\mathbf h_{g_k}^*
%(\mathbf q_g-\mathbf u_g)
%\right|^2
%}{
%\sum_{g'\neq g}
%|\mathbf h_{g_k}^*\mathbf f_{g'}|^2
%+
%\sigma_{a,g}^2
%\|\mathbf h_{r,g_k}^*\mathbf\Phi_g\|_2^2
%+
%\sigma_{g_k}^2
%}\\
\approx
\frac{
\left|\sqrt{p_g}
\mathbf h_{g_k}^*\mathbf q_g
-
\ell_{g_k}^{\mathrm{sig}}
\right|^2
}{
\sum_{g'\neq g}
|\mathbf h_{g_k}^*\mathbf f_{g'}|^2
+
\ell_{g_k}^{\mathrm{noise}}
+
\sigma_{g_k}^2
}.
%\end{aligned}
\label{eq_sinr_qu_loss}
\end{equation}
\subsubsection{Analysis on ${\mathbf h}_{g_k}^*\mathbf f_g' $: Inter-Group Interference}
Herein, although the MTZF-A beamforming enforces zero inter-group interference in the RC domain derived from~\eqref{eq_amtzf_beamformer}: $\tilde{\mathbf h}_{g'}^*\mathbf f_g = 0~ (\forall g'\neq g)$, this does not guarantee zero interference at individual user. In particular, since $\mathbf h_{g_k}$ generally deviates from $\tilde{\mathbf h}_g$, residual inter-group interference remains. To characterize this, we define the channel mismatch as $\Delta\mathbf h_{g_k}
\triangleq
\mathbf h_{g_k}-\tilde{\mathbf h}_g~(\forall g,k)$. Then, the inter-group interference experienced by user $g_k$:% can be expressed as
\begin{equation}
\begin{aligned}
\sum_{g'\neq g}
|\mathbf h_{g_k}^*\mathbf f_{g'}|^2
&=
\mathbf h_{g_k}^*
\mathbf F_{-g}\mathbf F_{-g}^*
\mathbf h_{g_k}=\Delta\mathbf h_{g_k}^*
\mathbf F_{-g}\mathbf F_{-g}^*
\Delta\mathbf h_{g_k}\\
&\le%\underbrace{\le}_{(d)}
\|\mathbf F_{-g}\|_2^2
\|\Delta\mathbf h_{g_k}\|_2^2\le P_{\mathrm T}\|\Delta\mathbf h_{g_k}\|_2^2.
\label{eq_interference_matrix_form}
\end{aligned}
\end{equation}
where $\mathbf F_{-g}\triangleq\left[\mathbf f_1 \cdots \mathbf f_{g-1} \mathbf f_{g+1} \cdots \mathbf f_G\right]$. %, and (d) from the Cauchy-Schwarz inequality.
This provides an important insight: when users in each group are spatially well-clustered such that $\|\Delta\mathbf h_{g_k}\|_2^2\ll1$~\cite{MMM, DRLaris}, the residual inter-group interference becomes negligible. 

\subsubsection{Analysis on $\mathbf h_{g_k}^*\mathbf q_g$: Intended Transmission Component}
To further interpret $\mathbf h_{g_k}^*\mathbf q_g$ in the numerator of~\eqref{eq_sinr_qu_loss}, by the definition of $\mathbf q_g$, we have
\begin{equation}
\begin{aligned}
&\mathbf h_{g_k}^*\mathbf q_g
=
\frac{
\mathbf h_{g_k}^*\tilde{\mathbf h}_g
}{
\|\tilde{\mathbf h}_g\|_2^2
}=
\frac{
(\tilde{\mathbf h}_g+\Delta\mathbf h_{g_k})^*\tilde{\mathbf h}_g
}{
\|\tilde{\mathbf h}_g\|_2^2
}=
1+
\frac{
\Delta\mathbf h_{g_k}^*\tilde{\mathbf h}_g
}{
\|\tilde{\mathbf h}_g\|_2^2
}\\
&\rightarrow\left|
\mathbf h_{g_k}^*\mathbf q_g-1
\right|
=
\left|
\frac{
\Delta\mathbf h_{g_k}^*\tilde{\mathbf h}_g
}{
\|\tilde{\mathbf h}_g\|_2^2
}
\right|
\le
\frac{
\|\Delta\mathbf h_{g_k}\|_2
}{
\|\tilde{\mathbf h}_g\|_2
},
\end{aligned}
\label{eq_hq_mismatch}
\end{equation}
Equation~\eqref{eq_hq_mismatch} shows that the deviation of $\mathbf h_{g_k}^*\mathbf q_g$ is $\frac{\Delta\mathbf h_{g_k}^*\tilde{\mathbf h}_g}{\|\tilde{\mathbf h}_g\|_2^2}$. Similar to~\eqref{eq_interference_matrix_form}, when the users in group $g$ are well-clustered so that $\frac{\|\Delta\mathbf h_{g_k}\|_2}{\|\tilde{\mathbf h}_g\|_2}\ll1$, $\mathbf h_{g_k}$ is well-aligned with $\tilde{\mathbf h}_g$, and thus $\mathbf h_{g_k}^*\mathbf q_g \approx 1$.
%More explicitly, by the Cauchy-Schwarz inequality,
%\begin{equation}
%\left|
%\mathbf h_{g_k}^*\mathbf q_g-1
%\right|
%=
%\left|
%\frac{
%\Delta\mathbf h_{g_k}^*\tilde{\mathbf h}_g
%}{
%\|\tilde{\mathbf h}_g\|_2^2
%}
%\right|
%\le
%\frac{
%\|\Delta\mathbf h_{g_k}\|_2
%}{
%\|\tilde{\mathbf h}_g\|_2
%},
%\label{eq_hq_bound}
%\end{equation}
%which confirms that $\mathbf h_{g_k}^*\mathbf q_g$ remains close to its nominal value as long as the inter-group channel dispersion is sufficiently small. XXXX
We will numerically demonstrate in Section~\ref{sec:num} that both $\|\Delta\mathbf h_{g_k}\|_2^2$ and $\frac{\|\Delta\mathbf h_{g_k}\|_2}{\|\tilde{\mathbf h}_g\|_2}$ is negligible within each user group under proper clustering. 

Therefore,~\eqref{eq_sinr_qu_loss} becomes
\begin{equation}
\mathrm{SINR}_{g_k}\approx
\frac{
\left|
\sqrt{p_g}
-
\ell_{g_k}^{\mathrm{sig}}
\right|^2
}{
\ell_{g_k}^{\mathrm{noise}}
+
\sigma_{g_k}^2
}.
\label{eq_sinr_qu_loss22}
\end{equation}
%This reveals two key factors governing the performance degradation. First, $\ell_{g_k}^{\mathrm{sig}}$ reduces the effective useful signal of group $g$, since a portion of the beamformer is consumed for inter-group interference suppression. Second, $\boldsymbol\Phi_g$ not only shapes the ARIS channel but also amplifies the internal ARIS noise through $\ell_{g_k}^{\mathrm{noise}}$. Therefore, unlike MTZF with PRIS that targets to minimize $\{\ell_{g_k}^{\mathrm{sig}}\}$ since there is no amplified noise~\cite{MMM}, from the perspective of ARIS, desirable $\boldsymbol\Phi_g$ should simultaneously reduce $\{\ell_{g_k}^{\mathrm{sig}}\}$ and $\{\ell_{g_k}^{\mathrm{noise}}\}$ observed by the users in group $g$.
This reveals two key factors governing the performance degradation. First, $\ell_{g_k}^{\mathrm{sig}}$ reduces the effective signal power of group $g$ due to the beamforming loss incurred by inter-group interference suppression. Second, $\boldsymbol\Phi_g$ not only shapes the cascaded channel but also amplifies the internal ARIS noise through $\ell_{g_k}^{\mathrm{noise}}$. Therefore, unlike MTZF with PRIS that focuses solely on minimizing $\{\ell_{g_k}^{\mathrm{sig}}\}$~\cite{MMM}, the proposed ARIS-based MTZF design must jointly mitigate both $\{\ell_{g_k}^{\mathrm{sig}}\}$ and $\{\ell_{g_k}^{\mathrm{noise}}\}$ in~\eqref{eq_group_loss_step1} and~\eqref{eq_group_noise_step1}. This leads to the following two-objective formulation:
\begin{equation}
%\min_{\mathbf\Phi_g}
\left(
\frac{
\tilde{\mathbf h}_g^*\mathbf A_g\tilde{\mathbf h}_g
}{
\|\tilde{\mathbf h}_g\|_2^2
},~
\sigma_{a,g}^2
\mathrm{tr}
\left(
\mathbf\Phi_g\mathbf\Phi_g^*\mathbf R_{r,g}
\right)
\right).
\label{eq_multiobjective_amtzf_rc}
\end{equation}
%subject to ARIS amplitude and power constraints in~\eqref{eq_original_problem}.
%Herein, since $\mathbf A_g\succeq \mathbf 0$, $\frac{\tilde{\mathbf h}_g^*\mathbf A_g\tilde{\mathbf h}_g}{\|\tilde{\mathbf h}_g\|_2^2}\ge0$.

To account for~\eqref{eq_multiobjective_amtzf_rc}, we adopt an $\epsilon$-constrained formulation~\cite{MVO}, where the MTZF-induced signal-loss is minimized subject to an explicit upper-bound on the ARIS-induced noise enhancement. The resulting problem is given by
\begin{equation}
\begin{aligned}
&\min_{\mathbf\Phi_g}~
\frac{
\tilde{\mathbf h}_g^*\mathbf A_g\tilde{\mathbf h}_g
}{
\|\tilde{\mathbf h}_g\|_2^2
}
\\
&\text{s.t.}~
\sigma_{a,g}^2
\mathrm{tr}
\left(
\mathbf\Phi_g\mathbf\Phi_g^*\mathbf R_{r,g}
\right) \le \epsilon_g, 0 \le |\phi_{g,m}|\le a_{g,\max}~( \forall m), \eqref{eq_aris_power_constraint},
%\\
%&
%\mathrm{tr}
%\left(
%\mathbf\Phi_g
%\left(
%\mathbf H_g\mathbf F\mathbf F^*\mathbf H_g^*
%+
%\sigma_{a,g}^2\mathbf I
%\right)
%\mathbf\Phi_g^*
%\right)
%\le P_{A,g},
\end{aligned}
\label{eq_amtzf_epsilon_rigorous}
\end{equation}
where $\epsilon_g>0$ specifies the maximum allowable amplified ARIS-noise level. Compared to the MTZF for PRIS~\cite{MMM},~\eqref{eq_amtzf_epsilon_rigorous} reveals a fundamental difference: while the objective still promotes alignment of $\tilde{\mathbf h}_g$ with the principal eigenvector of $\mathbf A_g$ as in the MTZF for PRIS, the feasible set is now restricted by the ARIS-induced noise amplification and output-power constraints. Hence, the optimal ARIS configuration must balance channel shaping and noise control simultaneously.

To further expose the structure of~\eqref{eq_amtzf_epsilon_rigorous}, we express the effective group channel in terms of the ARIS coefficients. Let $\tilde{\mathbf h}_g^*
=
\tilde{\mathbf h}_{d,g}^*
+
\boldsymbol\phi_g^*\mathbf B_g,
~
\mathbf B_g
\triangleq
\mathrm{diag}(\tilde{\mathbf h}_{r,g}^*)\mathbf H_g$, and define the augmented variable $\bar{\boldsymbol\phi}_g
=
\begin{bmatrix}
\boldsymbol\phi_g\\
1
\end{bmatrix},
~
\tilde{\mathbf h}_g^*
=
\bar{\boldsymbol\phi}_g^*\bar{\mathbf B}_g$, where $\bar{\mathbf B}_g
=
\begin{bmatrix}
\mathbf B_g\\
\tilde{\mathbf h}_{d,g}^*
\end{bmatrix}$. Then, the objective function becomes the generalized Rayleigh quotient $\frac{
\tilde{\mathbf h}_g^*\mathbf A_g\tilde{\mathbf h}_g
}{
\|\tilde{\mathbf h}_g\|_2^2
}
=
\frac{
\bar{\boldsymbol\phi}_g^*\mathbf U_g\bar{\boldsymbol\phi}_g
}{
\bar{\boldsymbol\phi}_g^*\mathbf V_g\bar{\boldsymbol\phi}_g
}$, where $\mathbf U_g=\bar{\mathbf B}_g\mathbf A_g\bar{\mathbf B}_g^*$ and $\mathbf V_g=\bar{\mathbf B}_g\bar{\mathbf B}_g^*$. Similarly, the ARIS-noise constraint can be written as $\bar{\boldsymbol\phi}_g^*\mathbf T_g\bar{\boldsymbol\phi}_g
\le \bar{\epsilon}_g$, where $\bar{\epsilon}_g=\frac{\epsilon_g}{\sigma_{a,g}^2}$ and $\mathbf T_g=\mathrm{diag}\left([\mathbf R_{r,g}]_{1,1},\cdots,[\mathbf R_{r,g}]_{M_g,M_g},0\right)$. Moreover, the ARIS output-power constraint becomes $\bar{\boldsymbol\phi}_g^*\bar{\mathbf P}_g\bar{\boldsymbol\phi}_g
\le P_{A,g}$, where $\bar{\mathbf P}_g\triangleq
\begin{bmatrix}
\mathbf P_g & \mathbf 0\\
\mathbf 0^* & 0
\end{bmatrix}$. Therefore,~\eqref{eq_amtzf_epsilon_rigorous} is equivalently:
\begin{equation}
\begin{aligned}
&\min_{\bar{\boldsymbol\phi}_g}~
\frac{
\bar{\boldsymbol\phi}_g^*\mathbf U_g\bar{\boldsymbol\phi}_g
}{
\bar{\boldsymbol\phi}_g^*\mathbf V_g\bar{\boldsymbol\phi}_g
}
\\
\text{s.t.}~
&
\bar{\boldsymbol\phi}_g^*\mathbf T_g\bar{\boldsymbol\phi}_g
\le \bar{\epsilon}_g,~
\bar{\boldsymbol\phi}_g^*\bar{\mathbf P}_g\bar{\boldsymbol\phi}_g
\le P_{A,g},
\\
&
|[\bar{\boldsymbol\phi}_g]_m|^2\le a_{g,\max}^2~(\forall m\le M_g),~
[\bar{\boldsymbol\phi}_g]_{M_g+1}=1.
\end{aligned}
\label{eq_amtzf_final_rigorous}
\end{equation}
Problem~\eqref{eq_amtzf_final_rigorous} can be interpreted as a constrained generalized Rayleigh quotient minimization, which is still non-convex due to the fractional objective and coupled quadratic constraints. To solve~\eqref{eq_amtzf_final_rigorous}, we adopt an FP-SCA approach. Let $f_g(\bar{\boldsymbol\phi}_g)
\triangleq
\frac{
\bar{\boldsymbol\phi}_g^*\mathbf U_g\bar{\boldsymbol\phi}_g
}{
\bar{\boldsymbol\phi}_g^*\mathbf V_g\bar{\boldsymbol\phi}_g
}$. At the $n$th FP iteration, define $\eta_g^{(n)}
\triangleq
\frac{
\bar{\boldsymbol\phi}_g^{(n)*}\mathbf U_g\bar{\boldsymbol\phi}_g^{(n)}
}{
\bar{\boldsymbol\phi}_g^{(n)*}\mathbf V_g\bar{\boldsymbol\phi}_g^{(n)}
}$, and consider the equivalent parametric problem
\begin{equation}
\begin{aligned}
&\min_{\bar{\boldsymbol\phi}_g}~
\bar{\boldsymbol\phi}_g^*
\mathbf H_g^{(n)}
\bar{\boldsymbol\phi}_g
\\
\text{s.t.}~
&
\bar{\boldsymbol\phi}_g^*\mathbf T_g\bar{\boldsymbol\phi}_g\le \bar\epsilon_g,~\bar{\boldsymbol\phi}_g^*\bar{\mathbf P}_g\bar{\boldsymbol\phi}_g\le P_{A,g},
\\
&
|[\bar{\boldsymbol\phi}_g]_m|^2\le a_{g,\max}^2~ (\forall m),~[\bar{\boldsymbol\phi}_g]_{M_g+1}=1,
\end{aligned}
\label{eq_parametric_problem}
\end{equation}
where $\mathbf H_g^{(n)}
\triangleq
\mathbf U_g-\eta_g^{(n)}\mathbf V_g$. Since $\mathbf H_g^{(n)}$ is generally indefinite,~\eqref{eq_parametric_problem} is still non-convex. To obtain a convex surrogate, we majorize the quadratic form at the current point $\bar{\boldsymbol\phi}_g^{(n)}$~\cite{mmtsp, mmtit}. Choose $\lambda_g^{(n)}\ge \lambda_{\max} \left(\mathbf H_g^{(n)}\right)$, and note that
\begin{equation}
\bar{\boldsymbol\phi}_g^*\mathbf H_g^{(n)}\bar{\boldsymbol\phi}_g
\le
\lambda_g^{(n)}\|\bar{\boldsymbol\phi}_g\|_2^2
-
2\Re \left\{
\mathbf b_g^{(n)*}\bar{\boldsymbol\phi}_g
\right\}
+
c_g^{(n)},
\label{eq_majorization}
\end{equation}
where $\mathbf b_g^{(n)}
\triangleq
\left(
\lambda_g^{(n)}\mathbf I-\mathbf H_g^{(n)}
\right)\bar{\boldsymbol\phi}_g^{(n)}$, and $c_g^{(n)}$ is a constant independent of $\bar{\boldsymbol\phi}_g$. Therefore, the $(n+1)$th SCA subproblem:
\begin{equation}
\begin{aligned}
&\min_{\bar{\boldsymbol\phi}_g}~
\lambda_g^{(n)}\|\bar{\boldsymbol\phi}_g\|_2^2
-
2\Re \left\{
\mathbf b_g^{(n)*}\bar{\boldsymbol\phi}_g
\right\}
\\
\text{s.t.}~
&
\bar{\boldsymbol\phi}_g^*\mathbf T_g\bar{\boldsymbol\phi}_g\le \bar\epsilon_g,~
\bar{\boldsymbol\phi}_g^*\bar{\mathbf P}_g\bar{\boldsymbol\phi}_g\le P_{A,g},
\\
&
|[\bar{\boldsymbol\phi}_g]_m|^2\le a_{g,\max}^2~(\forall m),~[\bar{\boldsymbol\phi}_g]_{M_g+1}=1.
\end{aligned}
\label{eq_sca_subproblem}
\end{equation}

Now let $\mathbf b_g^{(n)}
=
\begin{bmatrix}
\tilde{\mathbf b}_{g}^{(n)}\\
b_{g,0}^{(n)}
\end{bmatrix}$. Since both $\mathbf T_g$ and $\bar{\mathbf P}_g$ are diagonal, the non-constant part of~\eqref{eq_sca_subproblem} reduces to
\begin{equation}
\begin{aligned}
\min_{\boldsymbol\phi_g}~
&
\lambda_g^{(n)}\|\boldsymbol\phi_g\|_2^2
-
2\Re \left\{
\tilde{\mathbf b}_{g}^{(n)}\boldsymbol\phi_g
\right\}
\\
\text{s.t.}~
&
\sum_{m=1}^{M_g} t_{g,m}|\phi_{g,m}|^2 \le \bar\epsilon_g,~\sum_{m=1}^{M_g} p_{g,m}|\phi_{g,m}|^2 \le P_{A,g},
\\
&
|\phi_{g,m}|^2\le a_{g,\max}^2~ (\forall m),
\end{aligned}
\label{eq_separable_qcqp}
\end{equation}
where $t_{g,m}\triangleq [\mathbf T_g]_{m,m},~p_{g,m}\triangleq [\bar{\mathbf P}_g]_{m,m}$. Problem~\eqref{eq_separable_qcqp} is a convex quadratically constrained quadratic program (QCQP) with separable quadratic constraints. Its Karush-Kuhn-Tucker (KKT) conditions yield the following update of $\boldsymbol\phi_g^{(n+1)}=[\phi_{g,1}^{(n+1)}\cdots\phi_{g,M_g}^{(n+1)}]^{\mathrm T}$:
\begin{equation}
\phi_{g,m}^{(n+1)}=
e^{j\angle b_{g,m}^{(n)}}
\min \left\{
\frac{|b_{g,m}^{(n)}|}
{\lambda_g^{(n)}+\mu_g^{(n)}t_{g,m}+\nu_g^{(n)}p_{g,m}},a_{g,\max}
\right\},%~(\forall m),
\label{eq_waterfilling_update}
\end{equation}
where $\mu_g^{(n)}, \nu_g^{(n)}\ge 0$ are the dual variables associated with the ARIS-noise and output-power constraints, respectively. By substituting~\eqref{eq_waterfilling_update} into the two quadratic constraints:
\begin{equation}
\begin{aligned}
&\Psi_g^{(n)}(\mu,\nu)\\
&\triangleq
\sum_{m=1}^{M_g}
t_{g,m}
\min\left\{
\frac{|b_{g,m}^{(n)}|^2}
{\big(\lambda_g^{(n)}+\mu t_{g,m}+\nu p_{g,m}\big)^2},
a_{g,\max}^2
\right\},\\
&\Omega_g^{(n)}(\mu,\nu)\\
&\triangleq\sum_{m=1}^{M_g}
p_{g,m}
\min\left\{
\frac{|b_{g,m}^{(n)}|^2}
{\big(\lambda_g^{(n)}+\mu t_{g,m}+\nu p_{g,m}\big)^2},
a_{g,\max}^2
\right\},\\
&\rightarrow\Psi_g^{(n)}(\mu_g^{(n)},\nu_g^{(n)})\le \bar{\epsilon}_g,
~
\Omega_g^{(n)}(\mu_g^{(n)},\nu_g^{(n)})\le P_{A,g}.
\label{eq:dual_feasibility}
\end{aligned}
\end{equation}
For each fixed $\nu\ge 0$, every summand in~\eqref{eq:dual_feasibility} is a non-increasing continuous function of $\mu\ge 0$, since increasing $\mu$ enlarges the denominator $(\lambda_g^{(n)}+\mu t_{g,m}+\nu p_{g,m})^2$ and hence cannot increase the corresponding term. The same argument applies to $\nu$ for fixed $\mu$. Therefore, $\Psi_g^{(n)}(\mu,\nu)$ and $\Omega_g^{(n)}(\mu,\nu)$ are jointly continuous and separately non-increasing in $\mu$ and $\nu$. This monotonicity allows $(\mu_g^{(n)},\nu_g^{(n)})$ to be efficiently determined by a bisection search, which is given in Algorithm~\ref{alg:nb}.

%Equation~\eqref{eq_waterfilling_update} provides a closed-form-like interpretation of the proposed MTZF-A update. Herein, each ARIS coefficient is allocated according to the effective gain $|b_{g,m}^{(n)}|$, while being penalized by the noise-loading term $\mu_g^{(n)}t_{g,m}$ and the power-loading term $\nu_g^{(n)}p_{g,m}$. Hence, directions causing severe noise amplification or excessive ARIS power consumption are automatically suppressed. 
\begin{algorithm}[t]
\caption{Bisection Search for $(\mu_g,\nu_g)$}
\label{alg:nb}
\begin{algorithmic}[1]
%\State \textbf{Input:} $\bar{\epsilon}_g$, $P_{A,g}$, $\lambda_g^{(n)}$, $\{t_{g,m}\}$, $\{p_{g,m}\}$, $\{b_{g,m}^{(n)}\}$, $\varepsilon_\mu\ll1,\varepsilon_\nu\ll1$
\State \textbf {Initialize} $\nu^{\min}, \nu^{\max}$
\While{$\nu^{\max}-\nu^{\min}>\varepsilon_\nu$}
    \State Set $\nu = \frac{\nu^{\min}+\nu^{\max}}{2}$ and initialize $\mu^{\min}, \mu^{\max}$
    \While{$\mu^{\max}-\mu^{\min}>\varepsilon_\mu$}
        \State Set $\mu =\frac{\mu^{\min}+\mu^{\max}}{2}$ and compute $\Psi_g(\mu,\nu)$
        \If{$\Psi_g(\mu,\nu) > \bar{\epsilon}_g$}
            \State $\mu^{\min} \leftarrow \mu$
        \Else
            \State $\mu^{\max} \leftarrow \mu$
        \EndIf
    \EndWhile
    \State Set $\mu^\star = \frac{\mu^{\min}+\mu^{\max}}{2}$ and compute $\Omega_g(\mu^\star,\nu)$
    \If{$\Omega_g(\mu^\star,\nu) > P_{A,g}$}
        \State $\nu^{\min} \leftarrow \nu$
    \Else
        \State $\nu^{\max} \leftarrow \nu$
    \EndIf
\EndWhile
\State Set $\nu^\star = \frac{\nu^{\min}+\nu^{\max}}{2}$
\State \textbf{Output:} $(\mu_g^\star,\nu_g^\star)=(\mu^\star,\nu^\star)$
\end{algorithmic}
\end{algorithm}

\begin{algorithm}[t]
\caption{Proposed MTZF-A Framework}
\label{alg:amtzf_fp_sca}
\begin{algorithmic}[1]
%\State \textbf{Input:} $\{\mathbf h_{d,g_k},\mathbf h_{r,g_k},\mathbf H_g\}$, $P_{\mathrm T}$, $\{P_{A,g}\}$, $\{a_{g,\max}\}$, $\{\epsilon_g\}$, $\epsilon_m$.
\State \textbf{Initialize:} Feasible $\{\boldsymbol\phi_g^{(0)}\}_{g=1}^G$; compute $\{\tilde{\mathbf h}_g^{(0)}\}_{g=1}^G$.
\While{$\sum_{g=1}^{G}\|\boldsymbol\phi_g^{(n+1)}-\boldsymbol\phi_g^{(n)}\|_2^2\ge \epsilon_m$}
    \State Update $\mathbf F^{(n)}$ via~\eqref{eq_amtzf_beamformer} or~\eqref{eq_amtzf_structure}.
    \For{$g=1,\cdots,G$}
        \State Construct $\mathbf A_g^{(n)}$, $\mathbf U_g^{(n)}$, $\mathbf V_g^{(n)}$, $\mathbf T_g$, and $\bar{\mathbf P}_g^{(n)}$.
        \State Update $\eta_g^{(n)}$ and $\mathbf H_g^{(n)}=\mathbf U_g^{(n)}-\eta_g^{(n)}\mathbf V_g^{(n)}$.
        \State Set $\lambda_g^{(n)}\ge \lambda_{\max}(\mathbf H_g^{(n)})$ and compute $\mathbf b_g^{(n)}$.
        \State Obtain $(\mu_g^{(n)},\nu_g^{(n)})$ by Algorithm~\ref{alg:nb}.
        \State Update $\{\phi_{g,m}^{(n+1)}\}_{m=1}^{M_g}$ via~\eqref{eq_waterfilling_update}.
        \State Set $\mathbf\Phi_g^{(n+1)}=\mathrm{diag}(\boldsymbol\phi_g^{(n+1)})$.
    \EndFor
\EndWhile
\State \textbf{Output:} $\mathbf F$ and $\{\mathbf\Phi_g\}_{g=1}^G$.
\end{algorithmic}
\end{algorithm}

\subsection{Overall AO Framework and Complexity Discussion}
The complete procedure is summarized in Algorithm~\ref{alg:amtzf_fp_sca}. Since~\eqref{eq_majorization} is a global upper-bound tight at the current iterate, the objective value is non-increasing across iterations, and the proposed framework converges to a stationary point of~\eqref{eq_amtzf_final_rigorous}.

For the computational complexity of the proposed MTZF-A framework, the RC-based beamforming update requires the construction of $\tilde{\mathbf H}$ and the inversion of a $G\times G$ matrix. Hence, its complexity is $\mathcal O(NG^2+G^3)$. For each group $g$, constructing $\mathbf A_g$, $\mathbf U_g$, and $\mathbf V_g$ requires $
\mathcal O(GN^2 + M_gN^2 + M_g^2N)$, while each update in~\eqref{eq_waterfilling_update} needs $
\mathcal O(I_{\mu,\nu}M_g)$, where $I_{\mu,\nu}$ denotes the number of bisection steps used to determine $(\mu_g,\nu_g)$. Therefore, letting $I_{\mathrm{FP}}$ denote the number of FP-SCA iterations, the total complexity of the proposed MTZF-A algorithm is
\begin{equation}
\mathcal O\left(
I_{\mathrm{FP}}
\left[
N^2G^2 +G^3
+
\sum_{g=1}^{G}
\left( M_gN^2 + M_g^2N + I_{\mu,\nu}M_g
\right)
\right]
\right).
\label{eq_complexity_amtzf_final}
\end{equation}
Comparing~\eqref{eq_complexity_total_revised} and~\eqref{eq_complexity_amtzf_final}, the dominant ARIS-update complexity does not depend on $K$, and is reduced from the 3.5-order polynomial scaling of SDR, i.e., $\mathcal O(M_g^{3.5})$, to essentially quadratic/linear operations with respect to $M_g$. The same holds for the order of $N$, which decreases from 3 to 2. This is consistent with the low-complexity spirit of the original MTZF for PRIS~\cite{MMM}, which avoids large-scale AO and relies only on basic linear operations whenever possible. In other words, the proposed MTZF-A framework preserves the loss-minimization principle while explicitly accounting for active-noise and power constraints, and achieves a much more favorable complexity scaling. %Therefore, it is particularly suitable for practical large-scale multiple ARIS deployments.
\begin{table}[t]
\centering
\caption{System Parameters (Unless Referred)}
\label{tabsim}
\begin{tabular}{l c}
\toprule
\textbf{Parameter} & \textbf{Value} \\
\midrule
Number of antenna elements at BS $N$ & 24 \\
Number of ARIS elements $M_g$ & 24 \\
Number of users in each group $K_g$ & 6 \\
Number of groups $G$ & 4 \\
Transmit and ARIS power budget  $(P_{\mathrm T}, P_{A,g})$ & (24, 20)~[dBm]\\
Noise power $(\sigma_{g_k}^2, \sigma_{a,g}^2)$ & -90~[dBm]\\
Amplification gain at ARIS  $a_{g,\max}$ & 10~[dB]\\
PLE $(\eta_{\mathrm{BR}}, \eta_{\mathrm{RU}}, \eta_{\mathrm{BU}})$ & (2.3, 2.2, 4.5)~\cite{MMM} \\
Rician $K$-factor $(\kappa_{\mathrm{BR}}, \kappa_{\mathrm{RU}}, \kappa_{\mathrm{BU}})$ & (5, 7, 3)~[dB]~\cite{MMM} \\
\bottomrule
\end{tabular}
\end{table}

\begin{figure}[t]
	\begin{center}
		\includegraphics[width=0.75\columnwidth,keepaspectratio]%
		{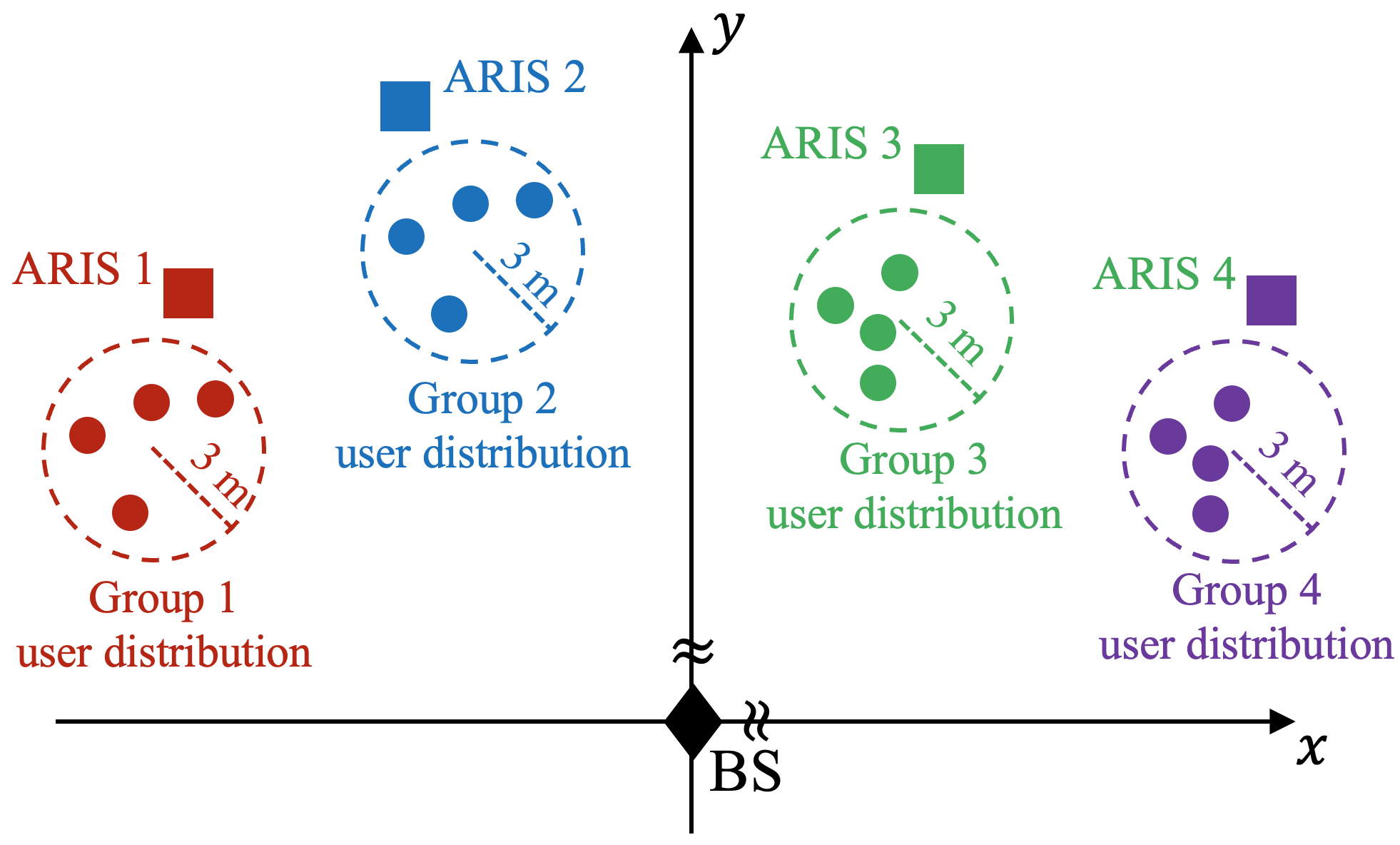}
		\caption{Illustration of simulation environment with $G=4$.}
		\label{fig_simenv}
	\end{center}
\end{figure}
\section{Numerical Results}
\label{sec:num}
For simulation, the BS, equipped with a uniform planar array (UPA), is located at $(0,0,10)$~m, while the $g$th ARIS is deployed at a height of 5~m near the center of the $g$th user group, where we assumed every $\{M_g\}$ is same. {Each group center is placed on the $xy$-plane, given by $(-30,15,0)$, $(-12,30,0)$, $(12,25,0)$, and $(30,15,0)$~m,} and the users in group $g$ are uniformly distributed within a circular area in $xy$-plane of radius 3~m around the corresponding center, where the $y$-coordinate of area is smaller than 40 and we assumed every $\{K_g\}$ is same. We place each ARIS sufficiently far apart to mitigate high channel correlation that may arise from closely spaced deployments, which would otherwise lead to noticeable performance degradation. The simulation environment is illustrated in Fig.~\ref{fig_simenv}. All channels follow a Rician fading model. The path loss at distance $d$ is modeled as $\mathrm{PL}(d) = \mu_0 \left(\frac{d}{d_0}\right)^{-\eta}$, where $\mu_0 = -45$~dB is the reference path loss at $d_0 = 1$~m. Detailed system parameters are in Table~\ref{tabsim}, where the path loss exponent (PLE) $\eta$ for BS-ARIS, ARIS-user, and BS-user links are denoted by $\eta_{\mathrm{BR}}$, $\eta_{\mathrm{RU}}$, and $\eta_{\mathrm{BU}}$, and the Rician $K$-factors are denoted by $\kappa_{\mathrm{BR}}$, $\kappa_{\mathrm{RU}}$, and $\kappa_{\mathrm{BU}}$, respectively. The BS and ARIS are assumed to have half-wavelength array spacing and are aligned parallel to the $xz$-plane. The results are averaged over $10^3$ independent channel realizations. For benchmarks, we consider the following representative schemes.
\begin{itemize}
\item \textbf{BD-P}~\cite{MMM}: PRIS counterpart of the proposed BD-A framework; BD beamforming under PRIS.
\item \textbf{MTZF-P}~\cite{MMM}: PRIS counterpart of the proposed MTZF-A framework; MTZF beamforming under PRIS.
{\item \textbf{AO-Based Single-ARIS}~\cite{drlarismm}: only one ARIS with a total of $M=\sum_{g=1}^{G} M_g$ reflecting elements is deployed at $(0, 50, 5)$~m to assist all users simultaneously. The complexity expression yield $\mathcal{O}(I_{\mathrm B}C_{\mathrm B}+I_{\mathrm R}C_{\mathrm R})$ for the AO-based single-ARIS benchmark~\cite{drlarismm}, where $C_{\mathrm B}=GK d(d^2+dKG^2+KG^3)$ and $C_{\mathrm R}=\sqrt{KL} d(d^2+dKL^2+KL^3)$ with $d=NG$ and $L=M+G+1$, and $I_{\mathrm B}$ and $I_{\mathrm R}$ count all BS and ARIS convex subproblem solves, respectively. In comparison, the MTZF-A complexity in~\eqref{eq_complexity_amtzf_final} becomes $\mathcal{O}\left(I_{\mathrm{FP}}(d^2+G^3+MN^2+NM^2/G+I_{\mu,\nu}M)\right)$, which exhibits more favorable scaling in $N$, $M$, and $K$.}
\end{itemize}

\begin{figure}[t]
  \centering
  \subfloat[]{%
    \includegraphics[width=0.24\textwidth]{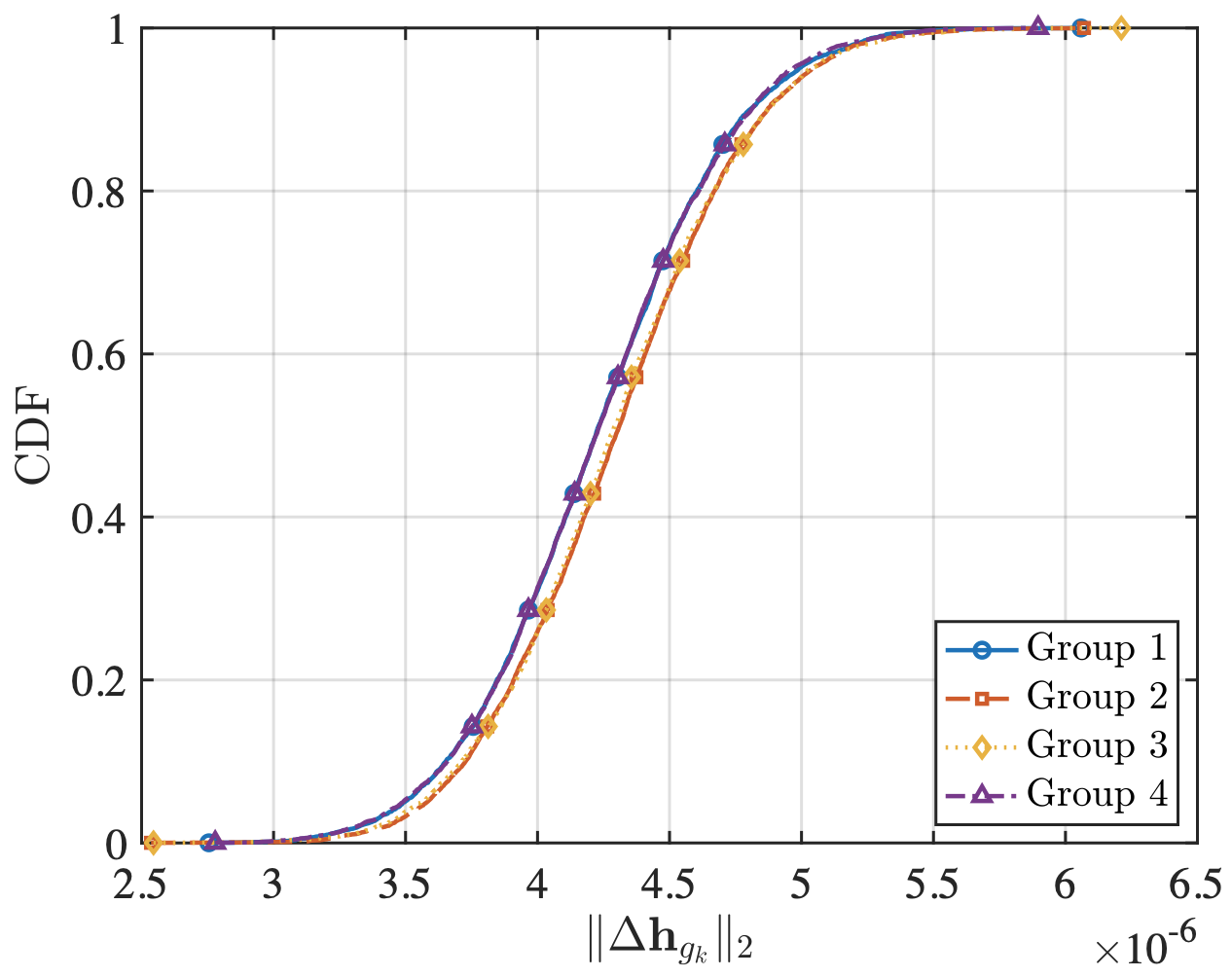}\label{fig_dcdfa}%
  }
  \subfloat[]{%
    \includegraphics[width=0.24\textwidth]{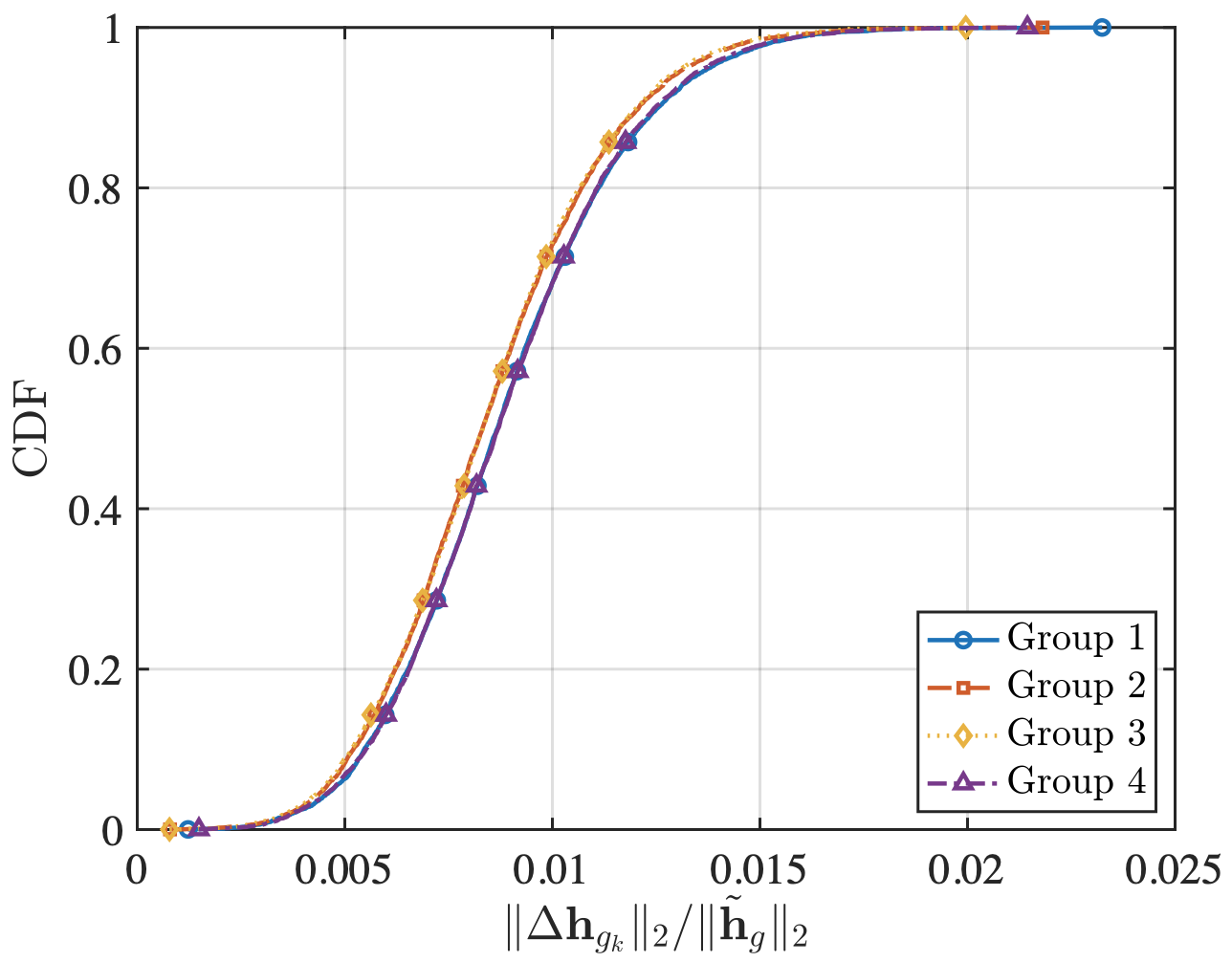}\label{fig_dcdf}%
  } 
\caption{CDF of (a) unnormalized and (b) $\|\tilde{\mathbf h}_g\|_2$-normalized channel mismatch for each group.}
  \label{fig_pc00}
\end{figure}
Fig.~\ref{fig_dcdfa} and~\ref{fig_dcdf} illustrates the cumulative distribution function (CDF) of the unnormalized/normalized channel mismatch $\|\Delta \mathbf h_{g_k}\|_2$ and $\frac{\|\Delta \mathbf h_{g_k}\|_2}{\|\tilde{\mathbf h}_g\|_2}$ for each group, respectively. It is observed that the mismatch values are concentrated in a small range, with the mean is $4.2\times 10^{-6}$ and 0.011, respectively. This indicates that the effective channels of users within each group are well-clustered around their corresponding RC, which implies that both mismatch criterion in~\eqref{eq_interference_matrix_form} and~\eqref{eq_hq_mismatch} can be regarded as negligible in practice. As a result, the RC-based approximation in our realistic clustered user deployments accurately captures the dominant channel characteristics, thereby justifying the use of the proposed framework.

\begin{figure}[t]
	\begin{center}
		\includegraphics[width=0.6\columnwidth,keepaspectratio]%
		{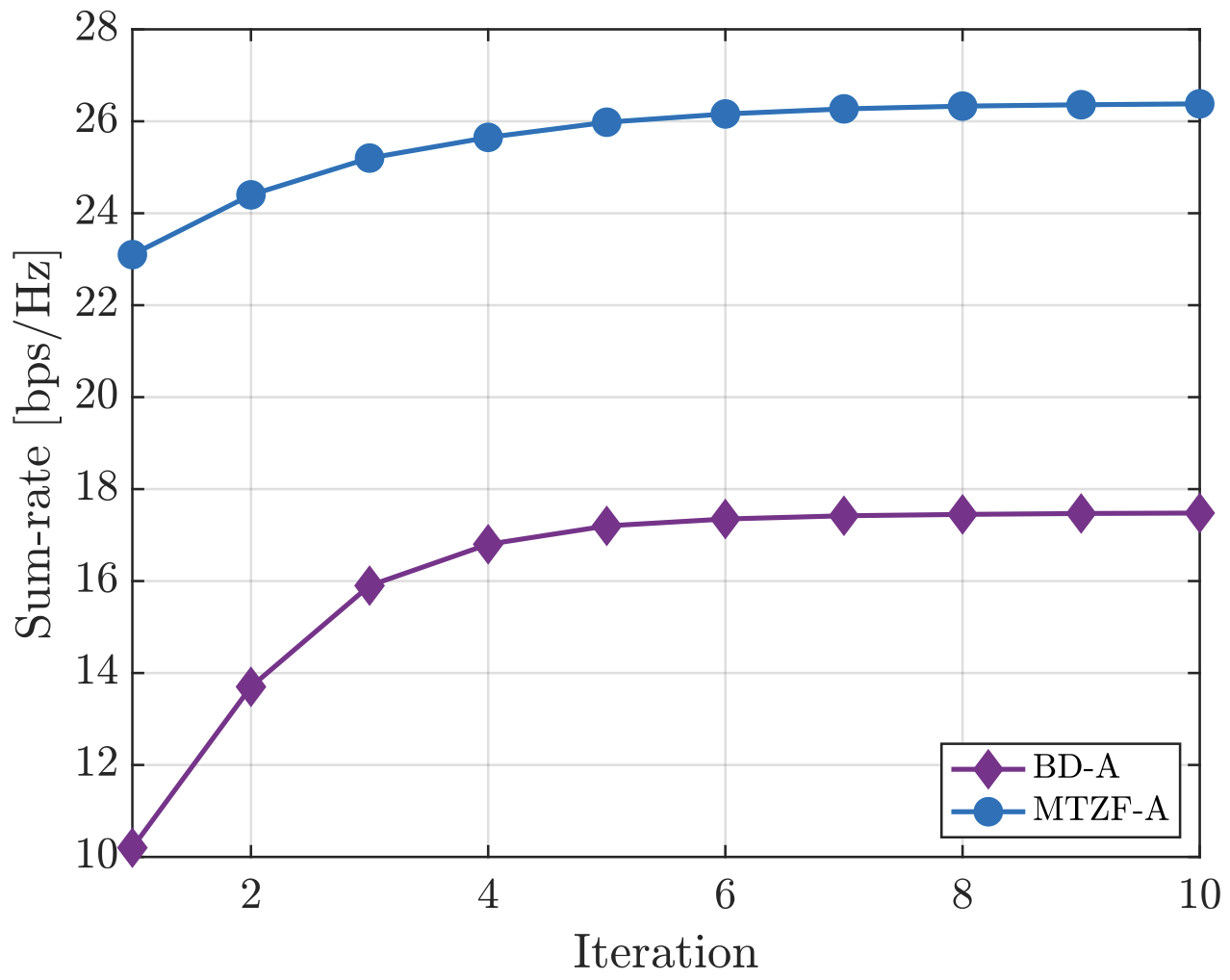}
		\caption{Convergence plot of the proposed framework.}
		\label{fig_conv}
	\end{center}
\end{figure}
Fig.~\ref{fig_conv} illustrates the convergence behavior of the proposed frameworks in terms of the sum-rate versus the iteration index. It is observed that both MTZF-A and BD-A exhibit fast convergence within a few iterations, demonstrating the effectiveness of the proposed frameworks. In particular, the proposed MTZF-A achieves a rapid increase in the sum-rate during the initial iterations and converges to a stable point within approximately five iterations, indicating efficient joint optimization of the beamforming and ARIS configurations. Similarly, BD-A also shows a monotonic improvement and converges within a small number of iterations, albeit to a lower performance level. The convergence behavior confirms that each subproblem in the proposed framework is well-structured to ensure consistent performance improvement at each iteration. Overall, these results validate the practical feasibility of the proposed frameworks with reliable convergence speed.

\begin{figure}[t]
	\begin{center}
		\includegraphics[width=0.6\columnwidth,keepaspectratio]%
		{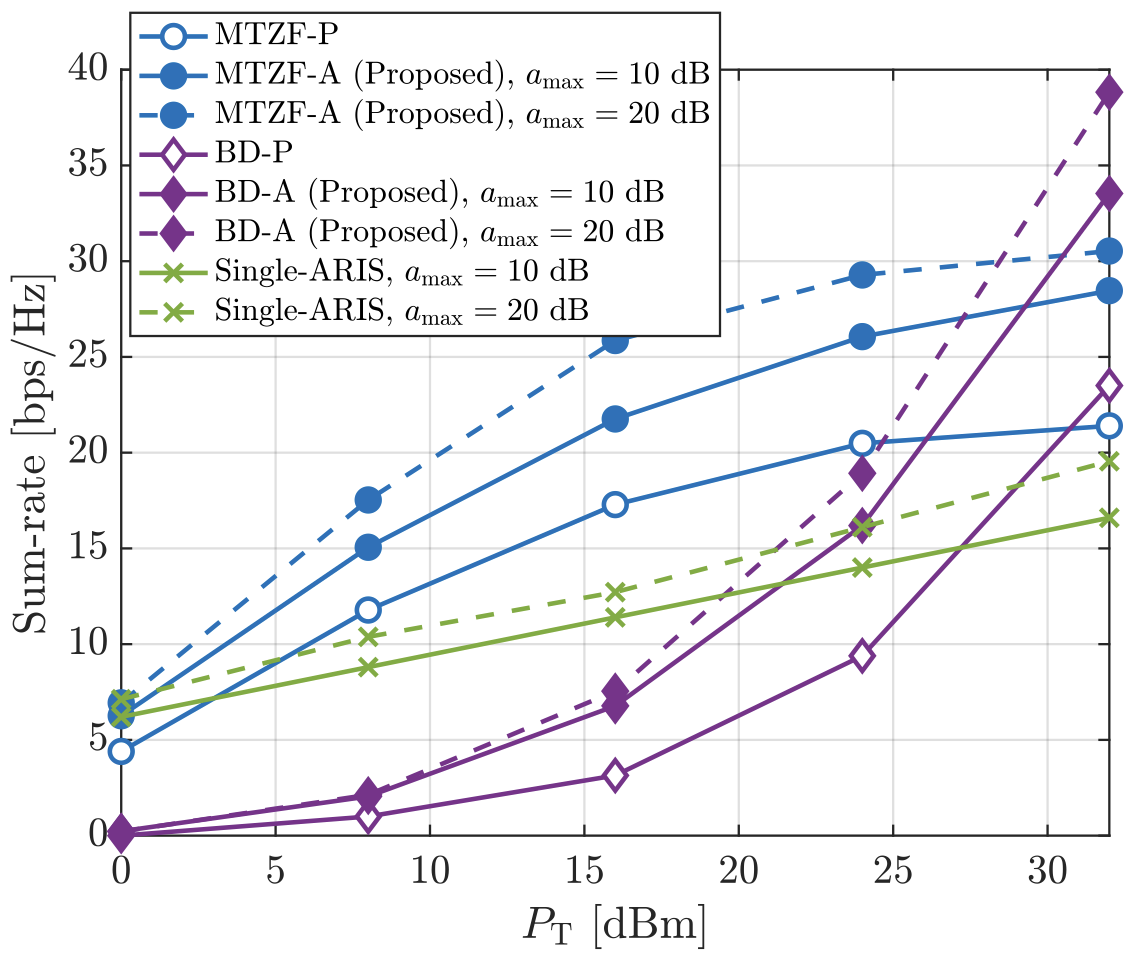}
		\caption{Average sum-rate performance according to $P_{\mathrm{T}}$ for the proposed framework and the baselines.}
		\label{fig_pt}
	\end{center}
\end{figure}
Fig.~\ref{fig_pt} shows the average sum-rate performance of the proposed frameworks and baselines with respect to $P_{\mathrm T}$ under different $a_{\max}$ values for ARIS-based frameworks. It is observed that the proposed MTZF-A approaches outperform the proposed BD-A counterpart over most of the $P_{\mathrm T}$ range. This is because the BD-A incurs a significant loss of useful signal power due to stringent null-space projection constraints, which is particularly detrimental in multi-group multicasting scenarios, whereas the MTZF-A mitigates dominant interference using low-dimensional RCs while preserving the intended signal power, leading to superior performance in the low-to-moderate $P_{\mathrm T}$ regime. The benefit of ARIS is also evident, as the ARIS-assisted schemes consistently outperform their passive counterparts, with (i) the performance gap increasing as $P_{\mathrm T}$ grows due to the amplification capability that compensates for multiplicative fading, and (ii) this gain is further enhanced as $a_{\max}$ increases. Moreover, the MTZF-A achieves higher performance than the single-ARIS benchmark despite its lower computational complexity, highlighting the effectiveness of distributed ARIS deployment with group-specific configurations. Finally, as $P_{\mathrm T}$ becomes large, the BD-A exhibits a steeper performance increase compared to the MTZF-A and single-ARIS frameworks since its interference-free structure allows the transmit power to be fully converted into useful signal power. In contrast, the MTZF-A becomes interference-limited due to residual inter-group interference arising from the RC-based approximation, which results in a gradual performance saturation despite increasing $P_{\mathrm T}$. Nevertheless, their overall performance remains inferior due to inherent signal power loss, indicating that preserving the effective signal subspace is generally more beneficial than strictly eliminating interference in practical multi-group multicasting systems.

%\begin{figure}[t]
%  \centering
%  \subfloat[]{%
%    \includegraphics[width=0.24\textwidth]{Fig/sr_n}\label{fig_n}%
%  }
%  \subfloat[]{%
%    \includegraphics[width=0.24\textwidth]{Fig/sr_mg}\label{fig_mg}%
%  } 
%  \caption{Average sum-rate performance according to (a) $N$ and (b) $M_g$ for the proposed framework and the baselines.}
%  \label{fig_nmg}
%\end{figure}
\begin{figure}[t]
	\begin{center}
		\includegraphics[width=0.6\columnwidth,keepaspectratio]%
		{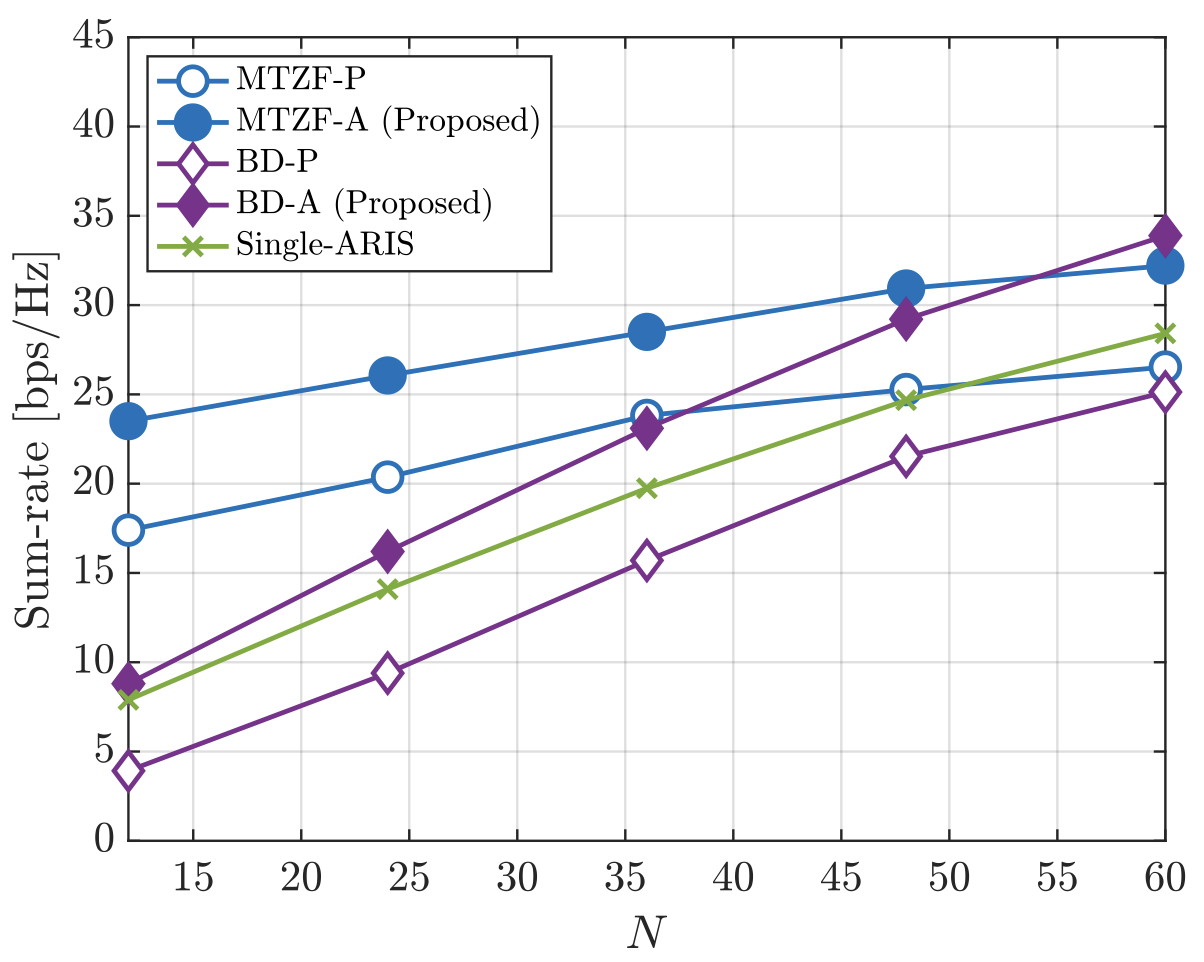}
		\caption{Average sum-rate performance according to $N$ for the proposed framework and the baselines.}
		\label{fig_n}
	\end{center}
\end{figure}
Fig.~\ref{fig_n} shows the average sum-rate performance of the proposed frameworks and baselines with respect to $N$. It is observed that the MTZF-based frameworks exhibit lower performance gain as $N$ increases than the BD-based ones, particularly the proposed BD-A, which achieve significant performance gains. This is because though large $N$ provides a higher array gain and improves the conditioning of $\tilde{\mathbf H}$~\cite{MMM}, the MTZF beamforming operates in $G$-dimensional domain, and therefore cannot fully exploit the additional spatial DoF provided by a larger $N$. In contrast, the BD-based approach directly exploits the increased spatial DoF as $N$ grows, which facilitates more efficient null-space projection for inter-group interference suppression while alleviating the loss of intended signal power. %As a result, the sum-rate of BD-A increases markedly with $N$, and its advantage becomes more pronounced in the large-antenna regime.
Consequently, it implies that the ``crossover'' point in terms of $P_{\mathrm T}$ in Fig.~\ref{fig_pt}, at which the BD-A outperforms the MTZF-A, shifts toward lower $P_{\mathrm{T}}$ as $N$ grows. Moreover, the superiority of the proposed frameworks over the single-ARIS benchmark confirms the effectiveness of distributed ARIS deployment with group-specific configurations in terms of sum-rate and computational complexity.

\begin{figure}[t]
	\begin{center}
		\includegraphics[width=0.6\columnwidth,keepaspectratio]%
		{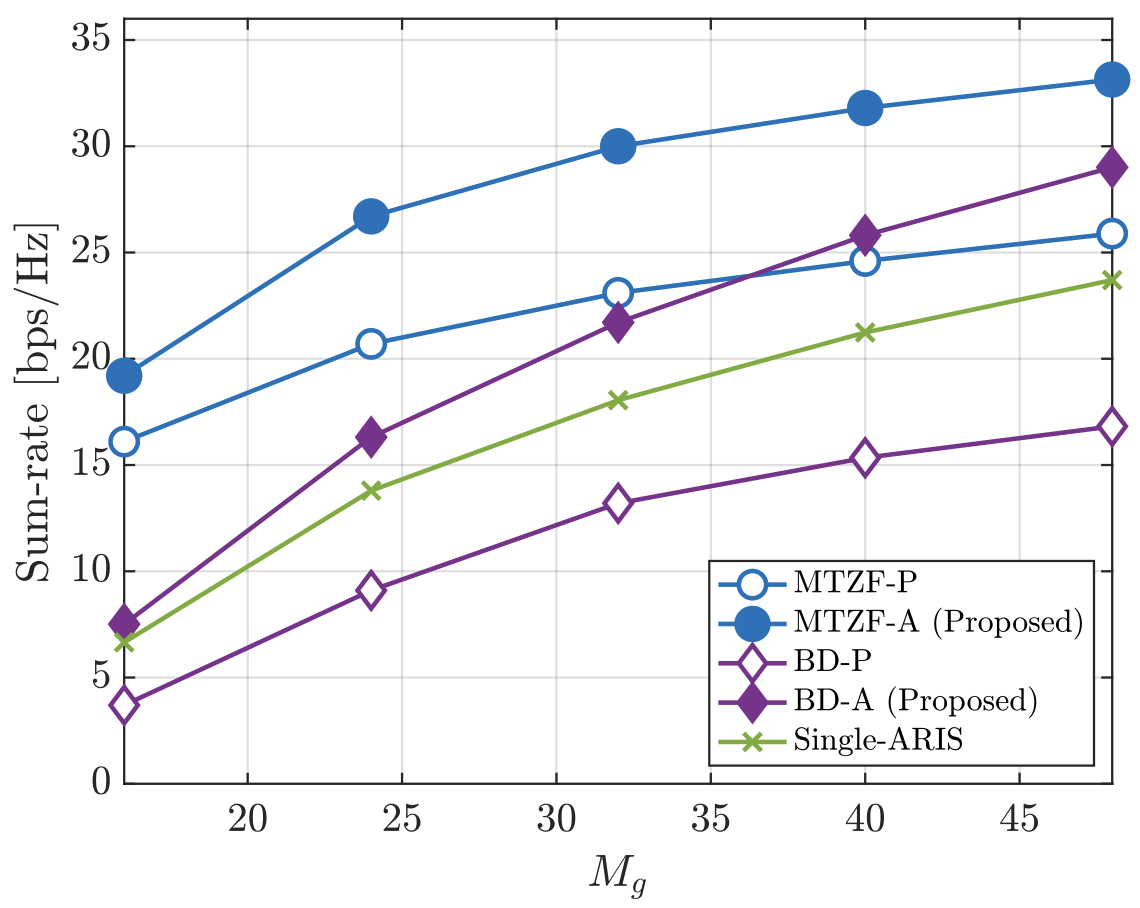}
		\caption{Average sum-rate performance according to $M_g$ for the proposed framework and the baselines.}
		\label{fig_mg}
	\end{center}
\end{figure}
Fig.~\ref{fig_mg} shows the average sum-rate performance of the proposed frameworks and baselines with respect to $M_g$. It is observed that all schemes benefit from increasing $M_g$ in the given range, since a larger number of reflecting elements provides higher array gain and more favorable channel shaping capability. In particular, the proposed MTZF-A consistently achieves the best performance over the entire range of $M_g$, while the performance gap over MTZF-P becomes larger as $M_g$ increases, demonstrating the benefit of active reflection. The BD-based schemes also show substantial improvement with $M_g$, and the gain of proposed BD-A over BD-P becomes more pronounced for large $M_g$ for the same reason. Moreover, the rate increase of the BD-based schemes is steeper than that of the MTZF-based schemes, implying that the performance gap between MTZF-A and BD-A gradually decreases as $M_g$ grows. This is because a larger ARIS offers stronger cascaded-link enhancement, which alleviates the intended signal loss caused by the stringent null-space projection in the BD. Nevertheless, MTZF-A still outperforms BD-A throughout the considered regime, indicating that preserving the effective signal subspace while mitigating inter-group interference through RC-based beamforming is more advantageous than strict interference nulling in practical multi-group multicasting systems. In addition, both proposed distributed-ARIS frameworks consistently outperform the single-ARIS benchmark, confirming the effectiveness of group-specific ARIS deployment and configuration with respect to sum-rate.

\begin{figure}[t]
	\begin{center}
		\includegraphics[width=0.8\columnwidth,keepaspectratio]%
		{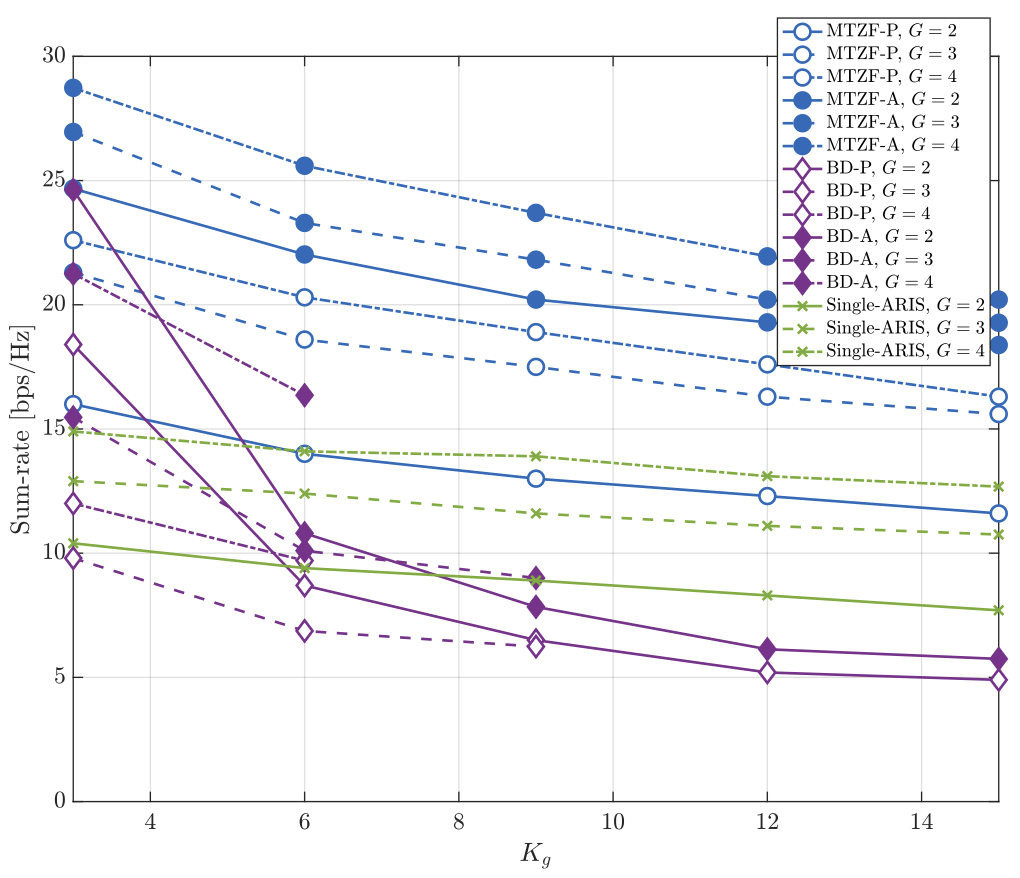}
		\caption{Average sum-rate performance according to $K_g$ for the proposed framework and the baselines.}
		\label{fig_kg}
	\end{center}
\end{figure}
Fig.~\ref{fig_kg} shows the average sum-rate performance of the proposed frameworks and baselines with respect to $K_g$. Note that for $G<4$, we considered the first $G$ groups in Fig.~\ref{fig_simenv}. Furthermore, the BD-based frameworks are evaluated only within the feasible region where the null-space condition is satisfied, i.e., $N > \breve{r}_g=\sum_{g'\neq g} K_{g'}$\footnote{Herein, under the considered Rician fading, $\breve{\mathbf H}_{\mathrm{tot},g}\in\mathbb{C}^{(K-K_g)\times N}$ with $K-K_g<N$ is full row-rank with probability one~\cite{riful}. Hence, in the generic case, $\breve r_g=\mathrm{rank}(\breve{\mathbf H}_{\mathrm{tot},g})=\min\left(N, K-K_g\right)$, and whenever $K-K_g<N$, we have $\breve r_g=\sum_{g'\neq g}K_{g'}$, and the feasibility condition for a nontrivial null-space reduces to $N>\sum_{g'\neq g}K_{g'}(=\breve r_g)$.}. For the considered setup with $N=24$, this implies $K_g<24$ for $G=2$, $K_g<12$ for $G=3$, and $K_g<8$ for $G=4$ ($\because$ every $\{K_g\}$ is same$\rightarrow \sum_{g'\neq g}K_{g'}=(G-1)K_g$), which already indicates that the BD-A inherently supports a more limited $K_g$ as $G$ increases. It is observed that the sum-rate of all schemes decreases as $K_g$ increases, since the multicast rate is limited by the worst-user channel within each group. This degradation is particularly severe for the BD-A, whose performance drops rapidly as $K_g$ grows due to the shrinking null-space dimension. Specifically, as the dimension of the aggregated interference channel increases with $K_g$, the above condition becomes harder to satisfy, which reduces the available DoF for constructing interference-free beamformers and results in significant desired signal power loss. In contrast, the MTZF-A exhibits a much slower performance degradation, as they rely on representative channels rather than strict null-space projection, thereby preserving more effective signal power even when $K_g$ increases. Consequently, the performance gap between the proposed MTZF-A and BD-A becomes more pronounced for larger $K_g$. Moreover, the proposed ARIS-based frameworks consistently outperform their PRIS-based counterparts, and this gain becomes more evident as $K_g$ increases, highlighting the role of active reflection in compensating for the increased multicast burden. Finally, all distributed-ARIS frameworks outperform the single-ARIS benchmark across the entire range of $K_g$, confirming the effectiveness of group-specific ARIS deployment in multi-group multicasting systems.

\begin{figure}[t]
	\begin{center}
		\includegraphics[width=0.8\columnwidth,keepaspectratio]%
		{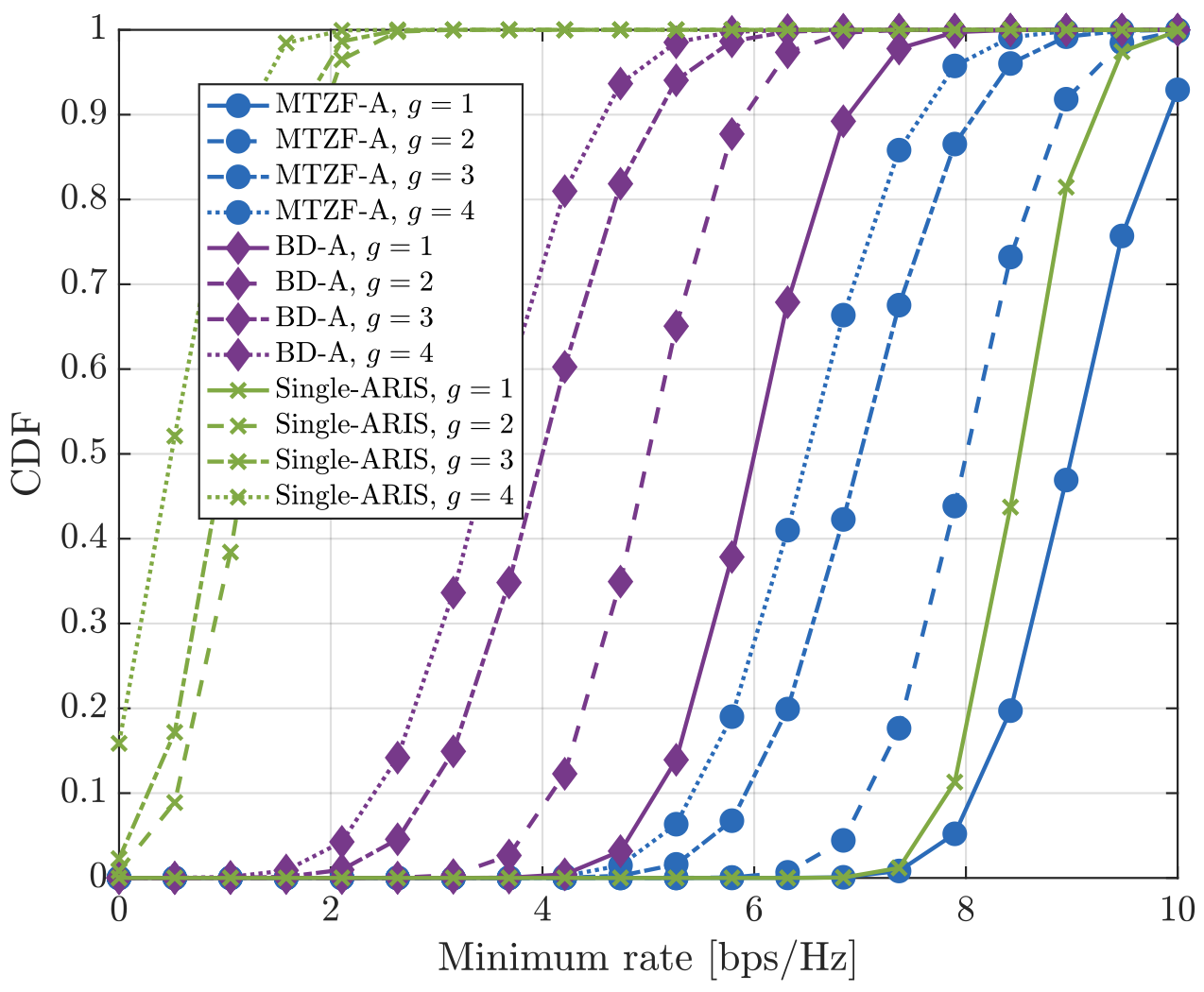}
		\caption{CDF of minimum rate for the proposed framework and the baselines.}
		\label{fig_cdfmr}
	\end{center}
\end{figure}
Fig.~\ref{fig_cdfmr} illustrates the CDF of the minimum rate across groups for the considered schemes. It is observed that both proposed MTZF-A and BD-A significantly outperform the single-ARIS baseline, as their CDFs are consistently shifted to the right for all groups, indicating an improved worst-user rate and enhanced fairness. This gain is attributed to the deployment of distributed ARISs, which enable group-specific channel enhancement and effectively reduce inter-group disparity. In contrast, the single-ARIS scheme tends to maximize the sum-rate by aggressively suppressing inter-group interference, but fails to provide uniformly favorable channel conditions for all groups. As a result, though it outperforms the proposed frameworks in low $P_{\mathrm T}$ regime, the system performance becomes bottlenecked by the weakest groups ($g=2\sim 4$), which appear in the leftmost region of the CDF. More specifically, the optimization is biased toward a single dominant group, namely, $g=1$, which is closest to the ARIS, while the remaining groups experience near-zero rates. Overall, these results demonstrate that the proposed distributed ARIS frameworks substantially improve user fairness by mitigating the multicast bottleneck and enhancing the minimum achievable rate compared to baselines.

\begin{figure}[t]
  \centering
  \subfloat[]{%
    \includegraphics[width=0.24\textwidth]{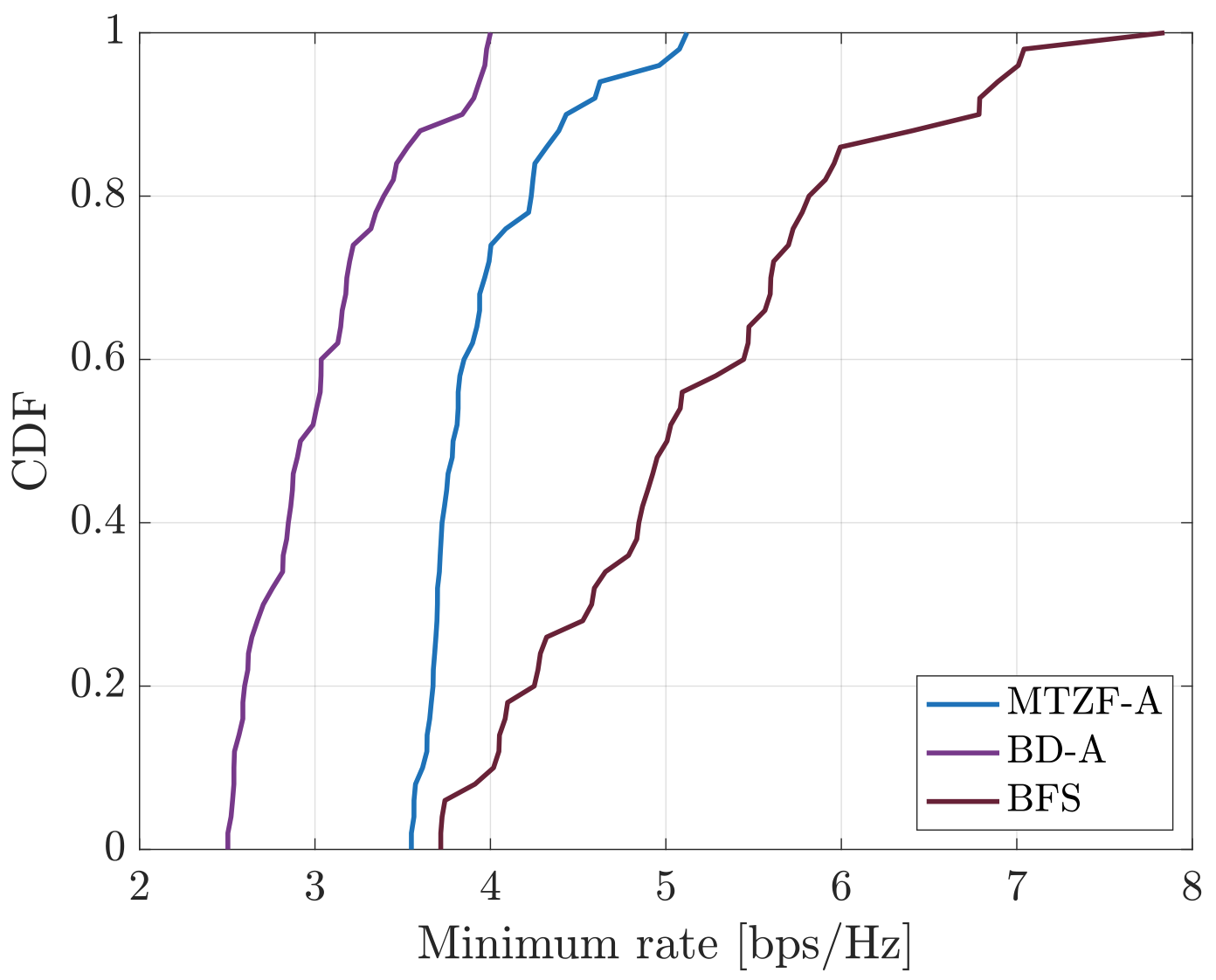}\label{fig_p16}%
  }
  \subfloat[]{%
    \includegraphics[width=0.24\textwidth]{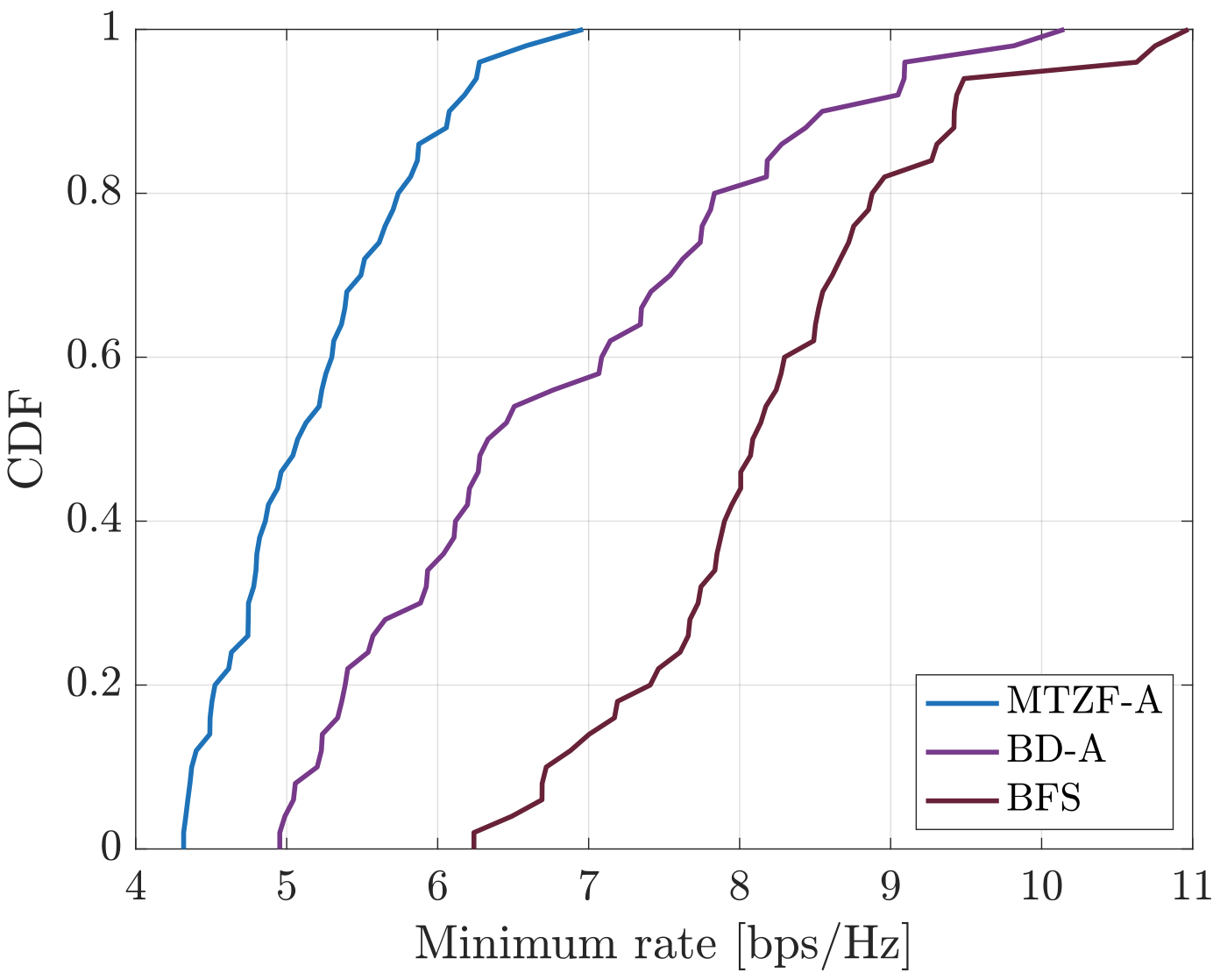}\label{fig_p32}%
  } 
  \caption{CDF of minimum rate for the proposed framework and the BFS with $G=2$, $K_g=3$, $N=6$, and $M_g=2$ with respect to (a) $P_{\mathrm{T}}=16$~dBm and (b) $P_{\mathrm{T}}=32$~dBm}
  \label{fig_pc}
\end{figure}
To assess the optimality of the proposed frameworks, Fig.~\ref{fig_pc} presents the CDF of the minimum rate by comparing them with the BFS benchmark with respect to $\{\boldsymbol\Phi_g\}$, which serves as a near-optimal reference. The results are shown for $P_{\mathrm T}=16$~dBm and $32$~dBm, where the BFS employs an exhaustively searching $b=3$-bit discrete ARIS phase and amplitude codebook. At $P_{\mathrm T}=16$~dBm, the proposed MTZF-A achieves a distribution that is closer to BFS than BD-A, which is consistent with the trend observed in Fig.~\ref{fig_pt}. This indicates that MTZF-A more effectively approaches the near-optimal performance in the low-power regime; the gap of mean between BFS and MTZF-A is 1.1~bps/Hz, which is 48\% smaller than that of BD-A. In contrast, at $P_{\mathrm T}=32$~dBm, BD-A becomes closer to BFS, again in agreement with Fig.~\ref{fig_pt}, implying that BD-A better exploits the high-power regime where interference suppression plays a more dominant role; the gap of mean between BFS and BD-A is 1.5~bps/Hz, which is 51\% smaller than that of MTZF-A. Overall, these results demonstrate that the proposed frameworks operate close to the BFS benchmark while maintaining lower complexity.

Overall, the results reveal a clear regime-dependent behavior, highlight the complementary nature. In particular, MTZF-A is preferred in scenarios with low-to-moderate $P_{\mathrm T}$, large $K_g$, or small $M_g$ and $N$, where the available spatial and ARIS DoF are limited and preserving the desired signal is critical. In contrast, BD-A becomes increasingly competitive as $P_{\mathrm T}$ or $N$ grows, as $M_g$ increases, or as $K_g$ decreases, where sufficient DoF enable effective interference suppression. %These results highlight the complementary nature of the two frameworks and demonstrate that their relative performance is fundamentally governed by the system resource conditions.

\section{Conclusion}
In this paper, we investigated distributed multiple-ARIS-assisted multi-group multicasting systems and showed that active reflection fundamentally changes the beamforming design by coupling signal enhancement, interference suppression, and noise amplification under power constraints. To address this, we proposed two complementary frameworks: BD-A, which exploits null-space projection with SDR-based ARIS optimization to eliminate inter-group interference, and MTZF-A, which leverages representative channels to enable a low-complexity design that balances signal preservation, residual interference, and ARIS-induced noise. The results revealed a clear regime-dependent behavior, where MTZF-A is preferable under limited DoF, while BD-A becomes advantageous when sufficient spatial resources allow effective interference suppression. Overall, the proposed frameworks provide a unified and scalable solution for distributed ARIS-assisted multicasting systems, offering both near-optimal performance and practical complexity for large-scale 6G deployments.

\bibliographystyle{IEEEtran}
\bibliography{IEEEexample}

\begin{thebibliography}{10}
\providecommand{\url}[1]{#1}
\csname url@samestyle\endcsname
\providecommand{\newblock}{\relax}
\providecommand{\bibinfo}[2]{#2}
\providecommand{\BIBentrySTDinterwordspacing}{\spaceskip=0pt\relax}
\providecommand{\BIBentryALTinterwordstretchfactor}{4}
\providecommand{\BIBentryALTinterwordspacing}{\spaceskip=\fontdimen2\font plus
\BIBentryALTinterwordstretchfactor\fontdimen3\font minus
  \fontdimen4\font\relax}
\providecommand{\BIBforeignlanguage}[2]{{%
\expandafter\ifx\csname l@#1\endcsname\relax
\typeout{** WARNING: IEEEtran.bst: No hyphenation pattern has been}%
\typeout{** loaded for the language `#1'. Using the pattern for}%
\typeout{** the default language instead.}%
\else
\language=\csname l@#1\endcsname
\fi
#2}}
\providecommand{\BIBdecl}{\relax}
\BIBdecl

\bibitem{ss6g}
F.~Tariq \emph{et~al.}, ``A speculative study on {6G},'' \emph{IEEE Wireless
  Commun.}, vol.~27, no.~4, pp. 118--125, Aug. 2020.

\bibitem{mapxmag}
H.-J. Moon \emph{et~al.}, ``{AI}-enhanced wide-area data imaging via massive
  non-orthogonal direct device-to-{HAPS} transmission,'' \emph{IEEE Commun.
  Mag.}, vol.~63, no.~11, pp. 76--82, Nov. 2025.

\bibitem{yhFD}
Y.~Kim \emph{et~al.}, ``A state-of-the-art survey on full-duplex network
  design,'' \emph{Proc. IEEE}, vol. 112, no.~5, pp. 463--486, May 2024.

\bibitem{multicastmag}
N.~Chukhno \emph{et~al.}, ``Approaching {6G} use case requirements with
  multicasting,'' \emph{IEEE Commun. Mag.}, vol.~61, no.~5, pp. 144--150, May
  2023.

\bibitem{multicastntn}
C.~C. González \emph{et~al.}, ``Multicasting over {6G} non-terrestrial
  networks: A softwarization-based approach,'' \emph{{IEEE} Veh. Technol.
  Mag.}, vol.~18, no.~1, pp. 91--99, Mar. 2023.

\bibitem{hjcoop}
H.-J. Moon and C.-B. Chae, ``Cooperative ground-satellite scheduling and power
  allocation for urban air mobility networks,'' \emph{{IEEE} J. Sel. Areas
  Commun.}, vol.~43, no.~1, pp. 218--233, Jan. 2025.

\bibitem{mmmosea}
M.~Dong and Q.~Wang, ``Multi-group multicast beamforming: Optimal structure and
  efficient algorithms,'' \emph{{IEEE} Trans. Signal Process.}, vol.~68, pp.
  3738--3753, 2020.

\bibitem{mmmum}
M.~Sadeghi \emph{et~al.}, ``Joint unicast and multi-group multicast
  transmission in massive {MIMO} systems,'' \emph{{IEEE} Trans. Wireless
  Commun.}, vol.~17, no.~10, pp. 6375--6388, Oct. 2018.

\bibitem{mmmf}
------, ``Max-min fair transmit precoding for multi-group multicasting in
  massive {MIMO},'' \emph{{IEEE} Trans. Wireless Commun.}, vol.~17, no.~2, pp.
  1358--1373, Feb. 2018.

\bibitem{lmmvt}
Y.~C.~B. Silva and A.~Klein, ``Linear transmit beamforming techniques for the
  multigroup multicast scenario,'' \emph{{IEEE} Trans. Veh. Technol.}, vol.~58,
  no.~8, pp. 4353--4367, Oct. 2009.

\bibitem{ratemm}
H.~Chen \emph{et~al.}, ``Joint power and subcarrier allocation optimization for
  multigroup multicast systems with rate splitting,'' \emph{{IEEE} Trans. Veh.
  Technol.}, vol.~69, no.~2, pp. 2306--2310, Feb. 2020.

\bibitem{RIST}
Q.~Wu \emph{et~al.}, ``Intelligent reflecting surface-aided wireless
  communications: A tutorial,'' \emph{IEEE Trans. Commun.}, vol.~69, no.~5, pp.
  3313--3351, May 2021.

\bibitem{RISvtm}
E.~Basar \emph{et~al.}, ``Reconfigurable intelligent surfaces for {6G}:
  Emerging hardware architectures, applications, and open challenges,''
  \emph{IEEE Veh. Technol. Mag.}, vol.~19, no.~3, pp. 27--47, Sep. 2024.

\bibitem{Luo_TVT23_RIS_ISAC}
H.~Luo \emph{et~al.}, ``{RIS}-aided integrated sensing and communication: Joint
  beamforming and reflection design,'' \emph{{IEEE} Trans. Veh. Technol.},
  vol.~72, no.~7, pp. 9626--9630, Jul. 2023.

\bibitem{btris}
J.~Yang \emph{et~al.}, ``Beam training for {RIS}-aided {ISAC} systems,''
  \emph{{IEEE} Trans. Wireless Commun.}, vol.~25, pp. 21\,199--21\,212, 2026.

\bibitem{CE1}
L.~Wei \emph{et~al.}, ``Channel estimation for {RIS}-empowered multi-user
  {MISO} wireless communications,'' \emph{{IEEE} Trans. Commun.}, vol.~69,
  no.~6, pp. 4144--4157, Jun. 2021.

\bibitem{HBRIS}
H.-B. Jeon \emph{et~al.}, ``An energy-efficient aerial backhaul system with
  reconfigurable intelligent surface,'' \emph{IEEE Trans. Wireless Commun.},
  vol.~21, no.~8, pp. 6478--6494, Aug. 2022.

\bibitem{mrismu}
H.~Chen and H.~Zhuang, ``{RIS}-assisted multicast-unicast transmission with
  {NOMA}: Adaptive user pairing, decoding ordering, and beamforming,''
  \emph{{IEEE} Trans. Wireless Commun.}, vol.~25, pp. 8723--8738, 2026.

\bibitem{MMM}
H.~Lee \emph{et~al.}, ``Multi-group multicasting systems using multiple
  {RIS}s,'' \emph{{IEEE} Trans. Wireless Commun.}, vol.~23, no.~8, pp.
  9488--9501, Aug. 2024.

\bibitem{mriscov}
J.~Zhang \emph{et~al.}, ``Robust covert multicasting aided by {STAR-RIS} with
  hardware impairment,'' \emph{{IEEE} Trans. Wireless Commun.}, vol.~23,
  no.~11, pp. 16\,172--16\,186, Nov. 2024.

\bibitem{DRLaris}
C.~Ding \emph{et~al.}, ``Multi-group multicasting using reconfigurable
  intelligent surfaces: A deep learning approach,'' \emph{{IEEE} Trans.
  Wireless Commun.}, vol.~24, no.~6, pp. 5337--5351, Jun. 2025.

\bibitem{mriseeo}
L.~Du \emph{et~al.}, ``Reconfigurable intelligent surfaces for energy
  efficiency in multicast transmissions,'' \emph{{IEEE} Trans. Veh. Technol.},
  vol.~70, no.~6, pp. 6266--6271, Jun. 2021.

\bibitem{mriscomp}
J.~Chen \emph{et~al.}, ``{CoMP} and {RIS}-assisted multicast transmission in a
  multi-{UAV} communication system,'' \emph{{IEEE} Trans. Commun.}, vol.~72,
  no.~6, pp. 3602--3617, Jun. 2024.

\bibitem{DF}
E.~Bj\"ornson \emph{et~al.}, ``Intelligent reflecting surface versus
  decode-and-forward: How large surfaces are needed to beat relaying?''
  \emph{IEEE Wireless Commun. Lett.}, vol.~9, no.~2, pp. 244--248, Feb. 2020.

\bibitem{aristut}
M.~Ahmed \emph{et~al.}, ``Active reconfigurable intelligent surfaces: Expanding
  the frontiers of wireless communication-a survey,'' \emph{{IEEE} Commun.
  Surveys Tuts.}, vol.~27, no.~2, pp. 839--869, Apr. 2025.

\bibitem{aris1}
Z.~Zhang \emph{et~al.}, ``Active {RIS} vs. passive {RIS}: Which will prevail in
  {6G}?'' \emph{{IEEE} Trans. Commun.}, vol.~71, no.~3, pp. 1707--1725, Mar.
  2023.

\bibitem{aris5}
R.~Long \emph{et~al.}, ``Active reconfigurable intelligent surface-aided
  wireless communications,'' \emph{IEEE Trans. Wireless Commun.}, vol.~20,
  no.~8, pp. 4962--4975, Aug. 2021.

\bibitem{aris8}
J.~Yang \emph{et~al.}, ``Robust transmission design for active {RIS}-aided
  systems,'' \emph{{IEEE} Trans. Veh. Technol.}, vol.~74, no.~7, pp.
  11\,591--11\,596, Jul. 2025.

\bibitem{HBFASARIS}
H.-B. Jeon \emph{et~al.}, ``Performance analysis and optimization of {FAS-ARIS}
  communications for {6G}: System modeling and analytical insights,''
  \emph{{IEEE} Trans. Wireless Commun.}, vol.~25, pp. 18\,965--18\,981, 2026.

\bibitem{wuo}
D.~Shin \emph{et~al.}, ``Worst-user outage probability minimization in active
  {RIS}-aided systems,'' vol.~15, pp. 6323--6327, 2026.

\bibitem{FARIS}
H.-B. Jeon, ``Fluid-active-{RIS} ({FARIS}): A unified {RIS} architecture with
  joint port selection and active reflection design,'' \emph{{IEEE} Trans.
  Commun.}, vol.~74, pp. 15\,399--15\,414, 2026.

\bibitem{aris2}
Q.~Zhu \emph{et~al.}, ``Joint beamforming designs for active reconfigurable
  intelligent surface: A sub-connected array architecture,'' \emph{{IEEE}
  Trans. Commun.}, vol.~70, no.~11, pp. 7628--7643, Nov. 2022.

\bibitem{arissub22}
W.~Hao \emph{et~al.}, ``Secure energy efficiency optimization for sub-connected
  active {RIS}-assisted {mmWave ISAC} system,'' \emph{{IEEE} Trans. Wireless
  Commun.}, vol.~25, pp. 3960--3977, 2026.

\bibitem{aris4}
K.~Zhi \emph{et~al.}, ``Active {RIS} versus passive {RIS}: Which is superior
  with the same power budget?'' \emph{{IEEE} Commun. Lett.}, vol.~26, no.~5,
  pp. 1150--1154, May 2022.

\bibitem{HBRIS22}
H.-B. Jeon and C.-B. Chae, ``Ampli-flection for {6G}: Active-{RIS}-aided aerial
  backhaul with full {3D} coverage,'' \emph{{IEEE} Trans. Wireless Commun.},
  vol.~25, pp. 14\,259--14\,273, 2026.

\bibitem{arisjsachap}
D.~Wang \emph{et~al.}, ``Active aerial reconfigurable intelligent surface
  assisted secure communications: Integrating sensing and positioning,''
  \emph{{IEEE} J. Sel. Areas Commun.}, vol.~42, no.~10, pp. 2769--2785, Oct.
  2024.

\bibitem{crbaris}
Q.~Zhu \emph{et~al.}, ``{Cramér-Rao} bound optimization for active
  {RIS}-empowered {ISAC} systems,'' \emph{{IEEE} Trans. Wireless Commun.},
  vol.~23, no.~9, pp. 11\,723--11\,736, Sep. 2024.

\bibitem{Doh}
H.~Do and N.~Lee, ``Finding globally optimal configuration of active {RIS} in
  linear time,'' \emph{IEEE Trans. Wireless Commun.}, vol.~23, no.~12, pp.
  18\,142--18\,153, Dec. 2024.

\bibitem{maris11}
B.~Wang \emph{et~al.}, ``Beamforming design for double-active-{RIS}-aided
  communication systems with inter-excitation,'' \emph{{IEEE} Trans. Wireless
  Commun.}, vol.~24, no.~7, pp. 5855--5870, Jul. 2025.

\bibitem{maris22}
S.~Singh \emph{et~al.}, ``Green multi-active {RIS}-aided secure full-duplex
  {IoT} networks with imperfect {CSI}: A power minimization approach,''
  \emph{IEEE Internet Things J.}, vol.~12, no.~8, pp. 10\,932--10\,947, Apr.
  2025.

\bibitem{drlarismm}
C.~Luo \emph{et~al.}, ``Optimization and {DRL}-based joint beamforming design
  for active-{RIS} enabled cognitive multicast systems,'' \emph{{IEEE} Trans.
  Wireless Commun.}, vol.~23, no.~11, pp. 16\,234--16\,247, Nov. 2024.

\bibitem{rsarismm}
B.~Lyu \emph{et~al.}, ``Robust secure transmission for active {RIS} enabled
  symbiotic radio multicast communications,'' \emph{{IEEE} Trans. Wireless
  Commun.}, vol.~22, no.~12, pp. 8766--8780, Dec. 2023.

\bibitem{ACE1}
H.~Chen \emph{et~al.}, ``Channel estimation and training design for active
  {RIS} aided wireless communications,'' vol.~12, no.~11, pp. 1876--1880, Nov.
  2023.

\bibitem{ACE2}
S.~Yang \emph{et~al.}, ``Active {3D} double-{RIS}-aided multi-user
  communications: Two-timescale-based separate channel estimation via bayesian
  learning,'' \emph{{IEEE} Trans. Commun.}, vol.~71, no.~6, pp. 3605--3620,
  Jun. 2023.

\bibitem{boyd}
S.~Boyd and L.~Vandenberghe, \emph{Convex Optimization}.\hskip 1em plus 0.5em
  minus 0.4em\relax Cambridge, UK: Cambridge Univ. Press, 2004.

\bibitem{sdr}
Z.-Q. Luo \emph{et~al.}, ``Semidefinite relaxation of quadratic optimization
  problems,'' \emph{{IEEE} Signal Process. Mag.}, vol.~27, no.~3, pp. 20--34,
  May 2010.

\bibitem{qosmm}
A.~Z. Yalcin \emph{et~al.}, ``Downlink {MU-MIMO} with {QoS} aware transmission:
  Precoder design and performance analysis,'' \emph{{IEEE} Trans. Wireless
  Commun.}, vol.~18, no.~2, pp. 969--982, Feb. 2019.

\bibitem{CE3}
J.~Chen \emph{et~al.}, ``Channel estimation for reconfigurable intelligent
  surface aided multi-user {mmWave} {MIMO} systems,'' \emph{IEEE Trans.
  Wireless Commun.}, vol.~22, no.~10, pp. 6853--6869, Oct. 2023.

\bibitem{mmopt}
M.~Dong and Q.~Wang, ``Multi-group multicast beamforming: Optimal structure and
  efficient algorithms,'' \emph{{IEEE} Trans. Signal Process.}, vol.~68, pp.
  3738--3753, 2020.

\bibitem{mmimozf}
C.~Zhang \emph{et~al.}, ``Performance analysis for massive {MIMO} downlink with
  low complexity approximate zero-forcing precoding,'' \emph{{IEEE} Trans.
  Commun.}, vol.~66, no.~9, pp. 3848--3864, Sep. 2018.

\bibitem{nsbok}
A.~Bjorck, \emph{Numerical Methods in Matrix Computations}.\hskip 1em plus
  0.5em minus 0.4em\relax New York, NY, USA: Springer, 2015.

\bibitem{ndp}
H.~Q. Ngo and E.~G. Larsson, ``No downlink pilots are needed in {TDD} massive
  {MIMO},'' \emph{{IEEE} Trans. Wireless Commun.}, vol.~16, no.~5, pp.
  2921--2935, May 2017.

\bibitem{scaleRIS}
K.~Zhi \emph{et~al.}, ``Power scaling law analysis and phase shift optimization
  of {RIS}-aided massive {MIMO} systems with statistical {CSI},'' \emph{{IEEE}
  Trans. Commun.}, vol.~70, no.~5, pp. 3558--3574, May 2022.

\bibitem{matrix}
R.~A. Horn and C.~R. Johnson, \emph{Matrix Analysis}.\hskip 1em plus 0.5em
  minus 0.4em\relax Cambridge University Press, 2012.

\bibitem{MVO}
K.~Miettinen, \emph{Nonlinear Multiobjective Optimization}.\hskip 1em plus
  0.5em minus 0.4em\relax Dordrecht, Netherlands: Kluwer Academic Publishers,
  1998.

\bibitem{mmtsp}
Y.~Sun \emph{et~al.}, ``Majorization-minimization algorithms in signal
  processing, communications, and machine learning,'' \emph{{IEEE} Trans.
  Signal Process.}, vol.~65, no.~3, pp. 794--816, Feb. 2017.

\bibitem{mmtit}
M.~U. Farooq \emph{et~al.}, ``Matrix majorization in large samples,''
  \emph{{IEEE} Trans. Inf. Theory}, vol.~70, no.~5, pp. 3118--3144, May 2024.

\bibitem{riful}
C.~Siriteanu \emph{et~al.}, ``{MIMO} zero-forcing detection analysis for
  correlated and estimated {Rician} fading,'' \emph{{IEEE} Trans. Veh.
  Technol.}, vol.~61, no.~7, pp. 3087--3099, Sep. 2012.

\end{thebibliography}

\end{document}